\documentclass[reprint,onecolumn,floats,floatfix,superscriptaddress,aip,jmp]{revtex4-2}

\usepackage{graphicx}
\usepackage{amsmath,amssymb,amsfonts,bm}
\usepackage[T1]{fontenc}
\usepackage[utf8]{inputenc}
\usepackage{lmodern}
\usepackage{ragged2e}
\usepackage{hyperref}

\def\be{ \begin{equation} }
\def\ee{ \end{equation} }
\def\bse{ \begin{subequations} }
\def\ese{ \end{subequations} }

\hypersetup{hidelinks,
  pdftitle={When an Approximation Matches the Exact Result: Application of DDP Asymptotics to Solvable Two-State Quantum Models},
  pdfauthor={Aida Shiroyan, Nikolay V. Vitanov, and Kalle-Antti Suominen}}
\newcommand{\sech}{\op{sech}}
\newcommand{\arsinh}{\op{arsinh}}
\newcommand{\artanh}{\op{artanh}}
\newcommand{\arcosh}{\op{arcosh}}

\newcommand{\modelHC}{\mathrm{CH}}
\newcommand{\LMSZ}{\mathrm{LMSZ}}
\newcommand{\tcell}[1]{\begin{minipage}[tbph]{\linewidth}\RaggedRight #1\end{minipage}}

\def\op{\operatorname}

\begin{document}

\title{When an Approximation Matches the Exact Result: Application of DDP Asymptotics to Solvable Two-State Quantum Models}

\author{Aida Shiroyan}
\affiliation{Center for Quantum Technologies, Department of Physics, Sofia University, James Bourchier 5 Blvd., 1164 Sofia, Bulgaria}

\author{Nikolay V. Vitanov}
\affiliation{Center for Quantum Technologies, Department of Physics, Sofia University, James Bourchier 5 Blvd., 1164 Sofia, Bulgaria}

\author{Kalle-Antti Suominen}
\affiliation{Laboratory of Quantum Optics, Department of Physics and Astronomy, University of Turku, 20014 Turku, Finland}

\date{\today}

\begin{abstract}
An asymptotic approximation is expected to reproduce the leading behavior of the exact result in an appropriate limit. We show that for several analytically solvable two-state quantum models, the Dykhne-Davis-Pechukas (DDP) approximation has a stronger property: its complex-time contributions can be combined to reproduce the exact transition probabilities. We evaluate the phase integrals to the complex transition points using the residues of the quasienergy differential and the asymptotic quasienergy gaps. The relative signs of the local connection factors are determined by the residues of the nonadiabatic coupling. For the Landau-Majorana-St\"uckelberg-Zener model, the single-point DDP formula yields the exact transition probability. For the Rosen-Zener, Allen-Eberly, Carroll-Hioe, reduced second Demkov-Kunike, and Kato-Nakamura-Lakshmanan models, geometric series constructed from the periodically repeated transition points reproduce the exact transition probabilities as well. For the Bambini-Berman model the contour series reproduces the real endpoint coherence, which determines the diabatic probability through the endpoint projection. For the general first Demkov-Kunike model, the known exact transition probability admits a double geometric representation governed by the two distinct contour periods. For the general second Demkov-Kunike model, the geometric mean of the probabilities obtained from two alternative DDP contour sums equals the known exact probability. This model also provides explicit bounds on the accuracy of the one-point DDP formula and reveals its nonuniformity in the weak-coupling adiabatic limit. The analysis establishes the relation between the periodicity of the transition points, the signs of their contributions, and the trigonometric and hyperbolic factors in the exact transition probabilities.
These results suggest a systematic approach to extending the DDP approximation beyond leading order and improving its accuracy for two-state models for which no exact solution is known.
\end{abstract}

\maketitle


\section{Introduction}
\label{sec:intro}

Driven two-state quantum systems occur in magnetic resonance, coherent atomic and molecular excitation, quantum information, condensed-matter physics, chemical physics, collision theory, and other branches of quantum physics. Many multistate problems can also be reduced exactly or approximately to effective two-state systems~\cite{Shore1990}. Exactly solvable two-state models are particularly useful for explicitly revealing the dependence of the quantum dynamics on the control parameters. Examples include the Rabi~\cite{Rabi1937}, Landau-Majorana-St\"uckelberg-Zener (LMSZ)~\cite{Landau1932,Majorana1932,Stueckelberg1932,Zener1932}, Rosen-Zener~\cite{RosenZener1932}, Allen-Eberly~\cite{AllenEberly1975}, Bambini-Berman~\cite{BambiniBerman1981}, Demkov-Kunike~\cite{DemkovKunike1969,SuominenGarraway1992}, Demkov~\cite{Demkov1964}, Nikitin~\cite{Nikitin1962}, Carroll-Hioe~\cite{HioeCarroll1985}, and Kato-Nakamura-Lakshmanan~\cite{KatoNakamuraLakshmanan2003} models. They are also an efficient benchmark for examining the validity of approximations to the time-dependent Schr\"odinger equation.

For analytic Hamiltonians with a nonvanishing real-time quasienergy gap and appropriate asymptotic boundary conditions, nonadiabatic transition probabilities are exponentially small in the adiabatic limit. Such transitions can be described by analytic continuation of the Hamiltonian into the complex-time plane. Dykhne derived the leading exponential dependence of the transition probability in terms of a phase integral terminating at a complex zero of the quasienergy splitting~\cite{Dykhne1960,Dykhne1962}. Davis and Pechukas developed the associated contour and connection theory, and Hwang and Pechukas formulated the corresponding complex-plane adiabatic theorem~\cite{DavisPechukas1976,HwangPechukas1977}. These results form the basis of the Dykhne-Davis-Pechukas (DDP) approximation.

The presence of several complex transition points gives rise to interference between the corresponding contributions~\cite{GeorgeLin1974,JoyeMiletiPfister1991}. Rigorous and geometric analyses of exponentially small transitions were developed in Refs.~\onlinecite{JoyeKunzPfister1991,Joye1993}, with applications to two-state systems in Refs.~\onlinecite{Suominen1991,VitanovSuominen1999}. Related theoretical developments involve geometric amplitude factors, superadiabatic evolution, Wentzel-Kramers-Brillouin (WKB) theory, and Lefschetz thimbles~\cite{Berry1990,BerryLim1993,Olver1974,Dingle1973,FukushimaShimazaki2020,Suzuki2024}. Applications to shaped pulses and nonlinear LMSZ models are discussed in Refs.~\onlinecite{VasilevVitanov2004,VasilevVitanov2005,AshhabIlinskayaShevchenko2022}. A comprehensive review of LMSZ physics is given in Ref.~\onlinecite{Ivakhnenko2023}.

Although the DDP method is derived as an asymptotic approximation, it yields the exact transition probability for the LMSZ model at arbitrary values of the coupling and chirp rate. Moreover, generalized DDP expressions reproduce the exact probabilities of several other solvable models~\cite{Suominen1992Thesis}. The purpose of the present paper is to investigate the mathematical origin of this property. In particular, we examine the role of complex transition points, poles of the quasienergy differential, imaginary-time periodicity, and the analytic continuation of the nonadiabatic coupling.

We evaluate the DDP phase integrals analytically using contour deformation and residue calculus. For periodically repeated transition points, the differences between successive phase integrals are determined by the periods of the quasienergy differential, while the relative signs of the local connection factors follow from the residues of the nonadiabatic coupling. In several models, the resulting geometric series reproduce the exact transition probabilities. We also examine the effect of asymptotic basis projections. For the two full Demkov-Kunike models, the contour actions and asymptotic gaps give compact factorizations of the known exact transition probabilities.

We recover the exact probabilities of the LMSZ, Rosen-Zener, Allen-Eberly, and reduced DK2 models, reconstruct the endpoint coherence in the Bambini-Berman model, and obtain contour-action factorizations by comparison with the known exact probabilities of the two full Demkov-Kunike models, extending earlier investigations based on the DDP approximation~\cite{Suominen1991,Suominen1992Thesis}. To our knowledge, the present work gives the first representations of the exact transition probabilities of the hyperbolic-secant model of Carroll and Hioe~\cite{HioeCarroll1985,HioeCarrollJOSAB1985} and the Kato-Nakamura-Lakshmanan model~\cite{KatoNakamuraLakshmanan2003} by geometric series of contour-derived DDP contributions.

The rectangular-pulse Rabi model and the symmetric exponential versions of the Demkov, Nikitin, and Carroll-Hioe models~\cite{Rabi1937,Demkov1964,Nikitin1962,CarrollHioe1986} are not considered in the present analysis. The rectangular pulse has discontinuous boundaries, and the symmetric exponential models generally have a cusp at $t=0$ owing to their dependence on $|t|$. These piecewise-analytic Hamiltonians require separate analytic continuations and matching at the nonanalytic points.

Section~\ref{sec:general} develops the general theory. Sections~\ref{sec:LMSZ} and~\ref{sec:limits} treat the LMSZ and DK1 models, respectively; Secs.~\ref{sec:hc}, \ref{sec:dk2}, and~\ref{sec:knl} treat the Carroll-Hioe, DK2, and Kato-Nakamura-Lakshmanan models, respectively. The results are compared in Sec.~\ref{sec:discussion}, with detailed calculations in the appendices.

\section{General DDP theory for multiple transition points}
\label{sec:general}

\subsection{Physical and adiabatic representations}
\label{sec:adiabatic-representation}

Let $\tau=t/T$, where $T$ measures the slow timescale, and let
$\{|1\rangle,|2\rangle\}$ be a fixed physical basis, also referred to
as the diabatic or laboratory basis. We consider the real-symmetric
two-state Hamiltonian
\begin{equation}
H(\tau)=\frac{\hbar}{2}
\begin{bmatrix}
-\Delta(\tau) & \Omega(\tau)\\
\Omega(\tau) & \Delta(\tau)
\end{bmatrix},
\label{eq:general-hamiltonian}
\end{equation}
where $\Omega(\tau)$ is the Rabi frequency and $\Delta(\tau)$ is the detuning. 
The physical state is written as
\begin{equation}
|\psi(\tau)\rangle
=c_1(\tau)|1\rangle+c_2(\tau)|2\rangle.
\label{eq:physical-state}
\end{equation}
The populations $|c_1(\tau)|^2$ and $|c_2(\tau)|^2$ are the populations measured in
this fixed basis.

Define the quasienergy gap in angular-frequency units and the mixing angle,
\bse
\begin{align}
\mathcal E(\tau)&=\sqrt{\Omega^2(\tau)+\Delta^2(\tau)},
\\
\sin\theta(\tau)&=\frac{\Omega(\tau)}{\mathcal E(\tau)},
\quad
\cos\theta(\tau)=\frac{\Delta(\tau)}{\mathcal E(\tau)}.
\end{align}
\label{eq:mixing-angle}
\ese
A real instantaneous eigenbasis consistent with these conventions is
\bse
\begin{align}
|\nu_+(\tau)\rangle
&=\sin\frac{\theta(\tau)}{2}|1\rangle
 +\cos\frac{\theta(\tau)}{2}|2\rangle,
\label{eq:nu-plus}\\
|\nu_-(\tau)\rangle
&=\cos\frac{\theta(\tau)}{2}|1\rangle
 -\sin\frac{\theta(\tau)}{2}|2\rangle,
\label{eq:nu-minus}
\end{align}
\ese
with
\begin{equation}
H(\tau)|\nu_\pm(\tau)\rangle
=\pm\frac{\hbar\mathcal E(\tau)}{2}|\nu_\pm(\tau)\rangle.
\end{equation}
Because the physical basis states are independent of $\tau$, direct
differentiation gives
\begin{equation}
\partial_\tau|\nu_+(\tau)\rangle=\frac{\theta'(\tau)}{2}|\nu_-(\tau)\rangle,
\quad
\partial_\tau|\nu_-(\tau)\rangle=-\frac{\theta'(\tau)}{2}|\nu_+(\tau)\rangle.
\label{eq:eigenvector-derivatives}
\end{equation}
Orthogonality therefore implies
\begin{equation}
\langle\nu_\pm(\tau)|\partial_\tau\nu_\pm(\tau)\rangle=0.
\label{eq:parallel-transport}
\end{equation}
Thus the real eigenvectors in Eqs.~\eqref{eq:nu-plus} and
\eqref{eq:nu-minus} already satisfy the parallel-transport gauge
condition on the physical real-time contour.

We expand the wavefunction in the instantaneous basis as
\be
|\psi(\tau)\rangle =
a_+(\tau)e^{-i\mathcal D(\tau)/2}|\nu_+(\tau)\rangle
+a_-(\tau)e^{i\mathcal D(\tau)/2}|\nu_-(\tau)\rangle,
\label{eq:adiabatic-expansion}
\ee
with
\begin{equation}
\mathcal D(\tau)=T\int_{\tau_0}^{\tau}\mathcal E(s)\,ds.
\label{eq:scaled-phase}
\end{equation}
In the model-specific sections and appendices, we write $E_m(\tau)$, $D(\tau)$, and $D_k$ for the corresponding specializations of $\mathcal E(\tau)$, $\mathcal D(\tau)$, and $\mathcal D_k$, respectively; the model index $m$ is omitted when unambiguous. The exact transition probability between asymptotic adiabatic branches is denoted by $P_{\rm na}^{m}$ and diabatic transfer by $P_d^{m}$.
The physical and adiabatic amplitudes are related by
\bse
\begin{align}
c_1(\tau)
&=a_+(\tau)e^{-i\mathcal D(\tau)/2}
  \sin\frac{\theta(\tau)}{2}
 +a_-(\tau)e^{i\mathcal D(\tau)/2}
  \cos\frac{\theta(\tau)}{2},
\label{eq:c1-from-ad}\\
c_2(\tau)
&=a_+(\tau)e^{-i\mathcal D(\tau)/2}
  \cos\frac{\theta(\tau)}{2}
 -a_-(\tau)e^{i\mathcal D(\tau)/2}
  \sin\frac{\theta(\tau)}{2}.
\label{eq:c2-from-ad}
\end{align}
\ese
Substitution into the Schr\"odinger equation gives
\begin{equation}
\frac{d a_+(\tau)}{d\tau}=g(\tau)e^{i\mathcal D(\tau)}a_-(\tau),
\quad
\frac{d a_-(\tau)}{d\tau}=-g(\tau)e^{-i\mathcal D(\tau)}a_+(\tau),
\label{eq:adiabatic-amplitudes}
\end{equation}
where Eq.~\eqref{eq:eigenvector-derivatives} yields
\begin{equation}
g(\tau)\equiv-\langle\nu_+(\tau)|\partial_\tau\nu_-(\tau)\rangle
=\frac{\theta'(\tau)}{2}
=\frac{\Delta(\tau)\Omega'(\tau)-\Omega(\tau)\Delta'(\tau)}{2\mathcal E(\tau)^2}.
\label{eq:g-definition}
\end{equation}
A prime denotes $d/d\tau$. On the real axis, the bra-ket expression is
the adiabatic derivative coupling. Its meromorphic continuation to complex time is precisely Eq.~\eqref{eq:g-definition}, obtained by continuing the real-axis bilinear form with a transpose, $-\nu_+(\tau)^T\partial_\tau\nu_-(\tau)=\theta'(\tau)/2$. The transpose preserves analyticity, in contrast to complex conjugation. This convention fixes the local connection factor in terms of $g(\tau)$.

The DDP method approximates nonadiabatic transition amplitudes between the adiabatic states. However, in many physical situations the system is prepared in a diabatic state and its final population is measured in the diabatic basis. To calculate these populations, we must account for the difference between the diabatic and adiabatic states at the beginning and at the end of the interaction.

Let $\mathcal S_{\rm ad}$ be the propagator in the adiabatic basis. The transition amplitude from the initial diabatic state $|m\rangle$ to the final diabatic state $|j\rangle$ is
\begin{equation}
\mathcal A^{\rm phys}_{m\rightarrow j}
=\sum_{\alpha,\beta=\pm}
\langle j|\nu_\alpha(\tau_f)\rangle
(\mathcal S_{\rm ad})_{\alpha\beta}
\langle\nu_\beta(\tau_i)|m\rangle.
\label{eq:physical-adiabatic-projection}
\end{equation}
In matrix notation, this relation reads
$\mathcal A^{\rm phys}
=\mathcal M(\tau_f)\mathcal S_{\rm ad}\mathcal M(\tau_i)^T$,
where
\begin{equation}
\mathcal M(\tau)=
\begin{bmatrix}
\sin(\theta(\tau)/2)&\cos(\theta(\tau)/2)\\
\cos(\theta(\tau)/2)&-\sin(\theta(\tau)/2)
\end{bmatrix}
\label{eq:M-Matrix-Def}
\end{equation}
is the transformation matrix between the adiabatic and diabatic bases. Note that $\mathcal M^T=\mathcal M^{-1}=\mathcal M$.

Since the dynamical phases have been removed from the amplitudes $a_\pm(\tau)$ in Eq.~\eqref{eq:adiabatic-amplitudes}, they must be restored before transforming back to the diabatic basis. We have
$\bm c(\tau)=\mathcal M(\tau)U_{\mathcal D}(\tau)\bm a(\tau)$,
where
$\bm c(\tau)=(c_1(\tau),c_2(\tau))^T$,
$\bm a(\tau)=(a_+(\tau),a_-(\tau))^T$, and
$U_{\mathcal D}(\tau)=\op{diag}(e^{-i\mathcal D(\tau)/2},
e^{i\mathcal D(\tau)/2})$.
Hence, if $\mathcal S_a$ is the propagator associated with
Eq.~\eqref{eq:adiabatic-amplitudes}, then
$\mathcal S_{\rm ad}=U_{\mathcal D}(\tau_f)\mathcal S_aU_{\mathcal D}^\dagger(\tau_i)$.

In most of the models studied below, the coupling vanishes at the beginning and at the end of the interaction, while the detuning remains nonzero. The diabatic and adiabatic states then coincide, possibly with their labels interchanged, depending on the signs of the initial and final detunings. The diabatic transition probability is therefore either the nonadiabatic transition probability or its complement.

The situation is different when the initial or final coupling does not vanish relative to the detuning. For instance, for $\theta(\tau_i)=\pi/2$, the initial diabatic state $|1\rangle$ is an equal superposition of the two adiabatic states. The final population then depends not only on the probabilities of transitions between the adiabatic states but also on the relative phases of the corresponding amplitudes. This distinction is particularly important in the Bambini-Berman model, in which the initial quasienergy gap vanishes and the limiting adiabatic basis must be used.

\subsection{Simple transition points and the \texorpdfstring{$\Gamma_k$}{Gamma-k} factors}
\label{sec:simple-transition-points}

The complex transition points $\tau_k$ are the points at which the two quasienergies become equal, i.e., $\mathcal E(\tau_k)=0$. These points play a central role in the DDP theory because they determine both the exponential factors and the interference between different contributions to the nonadiabatic transition amplitude.

We introduce the function
$f(\tau)=\mathcal E^2(\tau)=\Omega^2(\tau)+\Delta^2(\tau)$.
A transition point is called simple if
\begin{equation}
f(\tau_k)=0,
\quad
f'(\tau_k)\ne0.
\label{eq:simple-zero}
\end{equation}
In the vicinity of such a point, the quasienergy splitting behaves as
\begin{equation}
\mathcal E(\tau)=
\sqrt{f'_k}\,(\tau-\tau_k)^{1/2}
[1+O(\tau-\tau_k)],
\label{eq:local-gap-expansion}
\end{equation}
where $f'_k=f'(\tau_k)$. The corresponding phase integral is
\begin{equation}
\mathcal D(\tau)-\mathcal D_k
=\frac{2T}{3}\sqrt{f'_k}\,(\tau-\tau_k)^{3/2}
+O\bigl((\tau-\tau_k)^{5/2}\bigr),
\label{eq:local-phase-turning}
\end{equation}
where $\mathcal D_k=\mathcal D(\tau_k)$.
Thus, a simple zero of $f(\tau)$ is a square-root branch point of the quasienergy splitting. The branch of the square root is chosen by analytic continuation from the physical real-time axis.

While the quasienergy splitting vanishes at a transition point, the nonadiabatic coupling $g(\tau)$ in Eq.~\eqref{eq:g-definition} has a simple pole. Its residue can be calculated directly from the condition
$\Delta_k^2+\Omega_k^2=0$, or equivalently,
\begin{equation}
\Delta_k=\sigma_k i\Omega_k,
\quad
\sigma_k=\pm1,
\end{equation}
where $\Omega_k=\Omega(\tau_k)$ and
$\Delta_k=\Delta(\tau_k)$.

It is useful to express the nonadiabatic coupling as
\begin{equation}
g(\tau)=\frac{1}{4i}
\frac{d}{d\tau}
\ln\frac{\Delta(\tau)+i\Omega(\tau)}
        {\Delta(\tau)-i\Omega(\tau)}.
\end{equation}
At a simple transition point, one of the two functions
$\Delta(\tau)\pm i\Omega(\tau)$ has a simple zero, while the other is nonzero. Hence,
\begin{equation}
\op{Res}_{\tau=\tau_k}g(\tau)
=\frac{i\sigma_k}{4}.
\end{equation}

The residue determines the sign of the local DDP
connection factor, whereas its unit magnitude follows
from the two-state connection theory
(see Appendix~\ref{app:general-proof}). In the gauge
and orientation conventions used here,
\begin{equation}
\Gamma_k=4i\op{Res}_{\tau=\tau_k}g(\tau)
=-\sigma_k=\pm1.
\label{eq:gamma-result}
\end{equation}
The relative signs of these factors are essential when
several transition points contribute, because they
determine whether the corresponding amplitudes interfere
constructively or destructively. In the coherent sum,
each factor $\Gamma_k$ is accompanied by the intersection
number $n_k$, which accounts for the connection of the
transition point to the physical evolution contour.

The above result applies to isolated simple transition
points. Higher-order zeros of $f(\tau)$, including those
arising from the coalescence of simple transition points,
generally require a different local connection formula.


\subsection{Coherent multi-point sum and its asymptotic origin}
\label{sec:coherent-sum}

Suppose that the system is initially in the lower adiabatic state,
\begin{equation}
a_-(\tau_i)=1,\quad a_+(\tau_i)=0.
\end{equation}
Integration of the first of
Eqs.~\eqref{eq:adiabatic-amplitudes} gives the exact
integral relation
\begin{equation}
a_+(\tau_f)=
\int_C g(\tau)e^{i\mathcal D(\tau)}a_-(\tau)\,d\tau,
\label{eq:exact-volterra}
\end{equation}
where $C$ is the physical real-time contour connecting
$\tau_i$ and $\tau_f$.
In the adiabatic limit, the population of the upper
adiabatic state remains small. A natural approximation
is therefore to replace $a_-(\tau)$ by unity in the
integrand, which gives the first Volterra iteration,
\begin{equation}
a_+^{(1)}(\tau_f)=
\int_C g(\tau)e^{i\mathcal D(\tau)}\,d\tau.
\label{eq:first-volterra}
\end{equation}
By deforming the integration contour into the complex-time
plane, one can identify the transition points responsible
for the exponentially small transition amplitude.

The first Volterra iteration correctly determines the
leading exponential dependence but not its prefactor.
For an isolated simple transition point, it gives the
factor $\pi/3$ instead of unity. Higher Volterra
iterations contribute at the same exponential order,
and the two-state connection theory gives the normalized
prefactor $\Gamma_k=\pm1$ derived in the preceding
subsection (see Appendix~\ref{app:general-proof})
~\cite{DavisPechukas1976}.

Not all complex transition points necessarily contribute
to the transition amplitude. Whether a particular point
contributes depends on whether the physical real-time
contour can be connected to it by an appropriate contour
deformation on the quasienergy Riemann surface.
In the leading DDP construction, each isolated simple
transition point $\tau_k$ is associated with a
turning-point cycle $J_k$, determined by the complex
phase $\mathcal D(\tau)$. The corresponding cycles of
the integrand $g(\tau)e^{i\mathcal D(\tau)}$ are governed
by $i\mathcal D(\tau)+\log g(\tau)$ and approach the
turning-point cycles in the adiabatic limit
(Appendix~\ref{app:general-proof}).

Provided that no additional pole or endpoint-supported
cycles are required, the physical contour can be
represented as
\begin{equation}
[C]_{\rm DDP}
=\sum_{k\in\mathcal A(C)}n_k(C)[J_k].
\label{eq:relative-homology-decomposition}
\end{equation}
Here the square brackets denote contour classes on the
quasienergy Riemann surface: contours belonging to the
same class can be continuously deformed into one another
without crossing singularities or violating the
prescribed boundary conditions.
The integer $n_k(C)$ is the oriented intersection number
of the physical contour $C$ with the dual ascending
cycle $K_k$. For transverse intersections,
\begin{equation}
n_k=\sum_{p\in C\cap K_k}
\operatorname{sgn}\operatorname{Im}
\!\big[\overline{\dot C(p)}\,\dot K_k(p)\big],
\label{eq:nk}
\end{equation}
where $\dot C(p)$ and $\dot K_k(p)$ are the tangent
vectors of the two oriented contours at their
intersection $p$. Transition points with $n_k\ne0$
are called active and constitute the set $\mathcal A(C)$.
The intersection number accounts for both the
connectivity and the relative orientation of the
contours.

For each active transition point we define the phase
integral
\begin{equation}
\mathcal D_k[C_k]
=T\int_{C_k(\tau_0\to\tau_k)}
\mathcal E(\tau)\,d\tau,
\label{eq:contour-dependent-Dk}
\end{equation}
where $C_k$ is a path connecting the real-time reference
point $\tau_0$ to the transition point $\tau_k$ on the
appropriate quasienergy sheet. The path must be
specified because different paths may enclose poles
or pass through different sheets and therefore yield
different phase integrals.

The normalized contribution of an isolated simple
transition point to the nonadiabatic amplitude is
\begin{equation}
\mathcal A_k[J_k]\sim
\Gamma_k e^{i\mathcal D_k[C_k]}.
\label{eq:local-cycle-contribution}
\end{equation}
When several transition points contribute, their
amplitudes must be added coherently, with the
appropriate orientation factors,
\begin{equation}
\mathcal A_{-\to+}[C]\simeq
\sum_{k\in\mathcal A(C)}
n_k(C)\Gamma_k e^{i\mathcal D_k[C_k]}.
\label{eq:general-multipoint-amplitude}
\end{equation}
The corresponding transition probability is
\begin{equation}
P_{-\to+}[C]\simeq
\left|
\sum_{k\in\mathcal A(C)}
n_k(C)\Gamma_k e^{i\mathcal D_k[C_k]}
\right|^2.
\label{eq:general-multipoint-probability}
\end{equation}
This is the generalized multi-point DDP formula.

The physical meaning of the individual contributions
becomes particularly transparent if we write
$\mathcal D_k=\phi_k+i\varkappa_k$. Then
\begin{equation}
e^{i\mathcal D_k}=e^{-\varkappa_k}e^{i\phi_k},
\end{equation}
so that the imaginary part $\varkappa_k$ determines the
exponential suppression of the amplitude, whereas the
real part $\phi_k$ determines its phase.

Expanding Eq.~\eqref{eq:general-multipoint-probability},
we obtain
\be
P_{-\to+}\simeq
\sum_k |n_k\Gamma_k|^2e^{-2\varkappa_k}
+2\sum_{j<k}e^{-(\varkappa_j+\varkappa_k)}
\op{Re}\!\left[
n_jn_k\Gamma_j\Gamma_k^*
e^{i(\phi_j-\phi_k)}
\right].
\label{eq:multipoint-interference}
\ee
The first sum contains the probabilities associated
with individual transition points, whereas the second
sum describes the St\"uckelberg interference between
their amplitudes.

At fixed model parameters in the adiabatic limit,
the active points with the smallest imaginary action
determine the leading DDP contribution when all other
action differences $\varkappa_k-\varkappa_{\min}$ diverge.
With $\varkappa_{\min}=\min_{k\in\mathcal A(C)}\varkappa_k$, we have
\begin{equation}
\mathcal A_{-\to+}[C]=
\sum_{\varkappa_k=\varkappa_{\min}}
n_k\Gamma_k e^{i\mathcal D_k}
+o(e^{-\varkappa_{\min}}).
\end{equation}
If this leading sum vanishes owing to destructive
interference, contributions of higher asymptotic order
must be considered. In joint limits where an action difference stays finite, both terms can remain of the same exponential order even as $\varkappa_{\min}\to\infty$. The full DK2 model in Sec.~\ref{sec:full_DK2} provides an explicit example.

The generalized DDP sum can also be understood from
the WKB connection matrices. The passage through a
local connection region is represented by an upper
or lower triangular matrix,
\begin{subequations}
\begin{align}
\mathcal C_k^{(u)}
&=I+\mathcal N_k^{(u)}
=\begin{bmatrix}
1&s_k^{(u)}\\
0&1
\end{bmatrix},
\\
\mathcal C_k^{(l)}
&=I+\mathcal N_k^{(l)}
=\begin{bmatrix}
1&0\\
s_k^{(l)}&1
\end{bmatrix},
\end{align}
\label{eq:triangular-stokes-matrices}
\end{subequations}
where the coefficients $s_k^{(u,l)}$ contain the
corresponding connection factors and propagation
phases. The direction of the connection determines
which of the two triangular forms is appropriate.

The complete evolution is obtained from the ordered
product of the connection and propagation matrices.
Keeping only terms linear in the connection
coefficients yields the coherent multi-point DDP sum
in Eq.~\eqref{eq:general-multipoint-amplitude}.
Higher-order products describe successive connections
between the two adiabatic branches and may also
contribute to the final transition amplitude.

The distinction between the leading asymptotic
formula and the full connection problem is important
for the present work. In several of the exactly
solvable models studied below, the transition points
form periodically repeated families whose
contributions can be summed in closed form. These contour series reproduce the exact transition probabilities in several models; in the two full Demkov-Kunike models, the contour actions enter factorizations of the known exact connection probabilities.

\subsection{Contours, active points, poles, and endpoints}
\label{sec:contours-poles}

The deformation of the physical integration contour
into the complex-time plane is governed by the real
and imaginary parts of the phase integral
$\mathcal D(\tau)$. In the terminology adopted here,
the Stokes and anti-Stokes curves originating from
a transition point $\tau_k$ are defined by
\bse
\label{eq:stokes-definition}
\begin{align}
\text{Stokes:}\quad
&\op{Im}\left[\mathcal D(\tau)-\mathcal D_k\right]=0,
\\
\text{anti-Stokes:}\quad
&\op{Re}\left[\mathcal D(\tau)-\mathcal D_k\right]=0.
\end{align}
\ese
Along a Stokes curve the magnitude of the exponential
$e^{i\mathcal D(\tau)}$ remains constant, whereas along
an anti-Stokes curve its phase remains constant and
its magnitude varies. The ascending and descending
directions correspond to decreasing and increasing
$\op{Im}\mathcal D(\tau)$, respectively.

\begin{figure*}[tbph]
\centering
\includegraphics[width=0.80\textwidth]{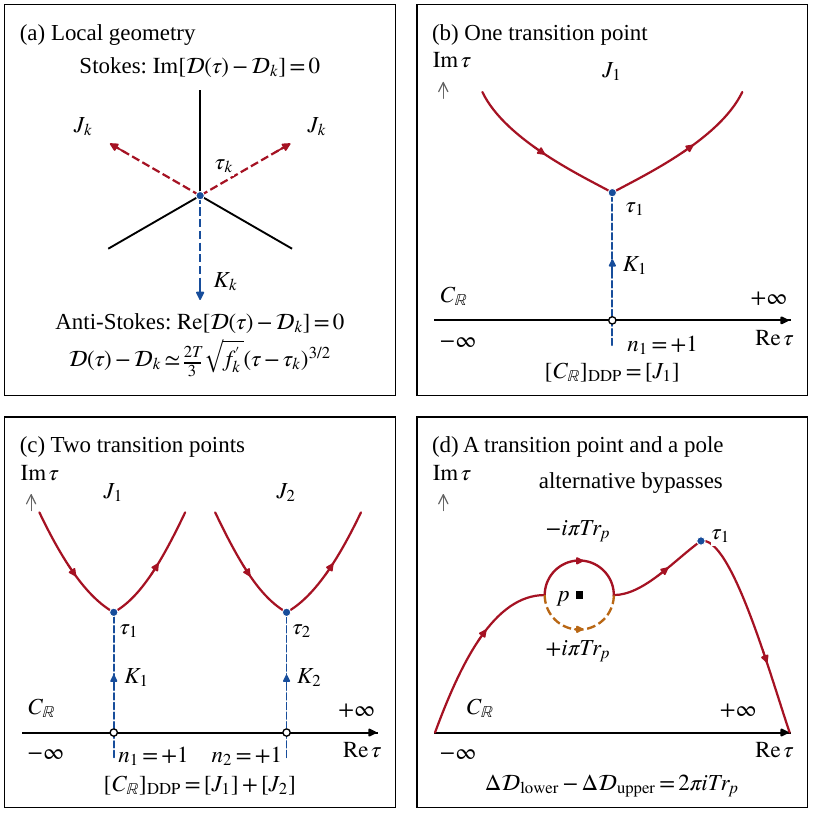}
\caption{Local geometry and global contour
deformation in the generalized DDP construction.
(a) Stokes (black solid) and anti-Stokes (dashed) curves
near a simple transition point. Red and blue arrows
indicate the descending and ascending directions on
the appropriate quasienergy sheets, respectively.
(b) One contributing transition point.
(c) Two contributing transition points.
The red solid curves in panels (b) and (c) represent
the turning-point cycles $J_k$, the blue dashed curves
the dual ascending cycles $K_k$, and the open circles
their intersections with the real-time contour
$C_{\mathbb R}$. Arrows in these panels indicate the
chosen contour orientations.
(d) Alternative deformations around a simple pole $p$
of the quasienergy splitting with residue $r_p$.
The upper (red solid) and lower (orange dashed)
semicircular bypasses produce phase increments
$-i\pi Tr_p$ and $+i\pi Tr_p$, respectively.
All contours are shown schematically in projection
onto the complex-time plane.}
\label{fig:contour-deformation}
\end{figure*}

As discussed in the preceding subsection, a complex
transition point contributes to the nonadiabatic
amplitude only if its dual ascending cycle intersects
the physical real-time contour with a nonzero
oriented intersection number,
\begin{equation}
n_k=\langle C_{\mathbb R},K_k\rangle\ne0.
\label{eq:active-intersection}
\end{equation}
This condition must be examined on the quasienergy
Riemann surface, rather than merely in its projection
onto the complex-time plane. The result is independent
of the particular choice of branch cuts used to
represent this surface.

Figure~\ref{fig:contour-deformation} illustrates the relation
between the local geometry at a simple transition point
and the global deformation of the integration contour.
Panel (a) shows the alternating Stokes and anti-Stokes
rays near a transition point.
Panels (b) and (c) illustrate the contour decomposition
for one and two active transition points, respectively.
In the first case, as in the LMSZ model, a single
contribution determines the transition amplitude.
In the second case, the two contributions interfere
according to Eq.~\eqref{eq:general-multipoint-probability}.
The two alternative pole bypasses in panel (d) differ
by one winding around the pole, leading to a phase
increment determined by its residue, as discussed below.

Besides the transition points, the complex-time
plane may contain poles of the nonadiabatic coupling
$g(\tau)$ and of the quasienergy splitting
$\mathcal E(\tau)$. These two types of singularities
affect the contour deformation in different ways.

Consider first an ordinary pole of $g(\tau)$ at
$\tau=p$, in a region where $\mathcal E(\tau)$ and
$\mathcal D(\tau)$ are analytic and single valued.
If two integration contours differ by $m_p$ windings
around this pole, the residue theorem gives
\begin{equation}
\mathcal A^{(1)}[C_2]-\mathcal A^{(1)}[C_1]
=2\pi i m_p\op{Res}_{\tau=p}
\left[g(\tau)e^{i\mathcal D(\tau)}\right].
\label{eq:g-pole}
\end{equation}
This is an additive contribution to the first
Volterra iteration.

A pole of the quasienergy splitting has a different
effect, because it changes the phase integral itself.
Suppose that $\mathcal E(\tau)$ has a simple pole
at $\tau=p$, with residue $r_p$,
\begin{equation}
\mathcal E(\tau)=\frac{r_p}{\tau-p}+O(1).
\end{equation}
The corresponding phase integral contains a
logarithmic term,
\begin{equation}
\mathcal D(\tau)=Tr_p\ln(\tau-p)
+\text{regular terms}.
\end{equation}
Consequently, a counterclockwise winding around
the pole changes the phase integral by
$2\pi iTr_p$, whereas a semicircular bypass
contributes $\pm i\pi Tr_p$. The corresponding
changes in the exponential factors are
\bse
\begin{align}
\Delta\mathcal D_{\rm full}&=2\pi iTr_p,
\qquad
e^{i\mathcal D(\tau)}
\xrightarrow{\rm full}
e^{-2\pi Tr_p}e^{i\mathcal D(\tau)},
\\
\Delta\mathcal D_{\rm ind}&=\pm i\pi Tr_p,
\qquad
e^{i\mathcal D(\tau)}
\xrightarrow{\rm ind}
e^{\mp\pi Tr_p}e^{i\mathcal D(\tau)}.
\label{eq:half-residue}
\end{align}
\ese
The semicircular contribution is evaluated in the
limit of vanishing bypass radius. Its sign depends
on the direction in which the pole is bypassed,
and the residue $r_p$ is evaluated on the
corresponding quasienergy sheet.

Thus, whereas an ordinary pole of the nonadiabatic
coupling produces an additive contribution to the
first Volterra integral, a pole of the quasienergy
splitting produces a multiplicative factor in the
DDP exponential. Depending on whether its residue
is real, imaginary, or complex, this factor changes
the magnitude, the phase, or both the magnitude and
the phase of the transition amplitude.

This distinction is particularly important for
Hamiltonians that are periodic in imaginary time.
In such systems, the phase integrals associated
with periodically repeated transition points
may differ by constant increments determined by
the poles of $\mathcal E(\tau)$ and its asymptotic
values. Their exponential contributions then
form geometric series, which can be summed in
closed form. The corresponding contour relations
are derived in Appendix~\ref{app:contours}.

Finally, the above construction assumes isolated
simple transition points separated from other
singularities and from the endpoints of the
evolution. When transition points coalesce, or
when the quasienergy gap vanishes at an asymptotic
endpoint, the isolated-point connection formula
is generally insufficient. Such situations
require appropriate uniform connection formulas
or an explicit treatment of the limiting
adiabatic states
~\cite{Joye1993,FukushimaShimazaki2020}.


\subsection{Periodic geometric resummations}
\label{sec:periodic-resummation}

For the auxiliary dimensionless contour scales, $\phi$ denotes half a paired real-action difference
(with $\phi_k=\op{Re}\mathcal D_k$ for an individual action),
$\varkappa$ an imaginary action, $\xi$ half an imaginary action
difference, and $\beta$ the endpoint scale. The imaginary
action increment is $2i\beta$ for a single ladder and
$4i\beta$ for a four-family cell. For unequal
endpoint gaps, we write $\beta_\pm=\pi TE_\pm/2$; in full DK2
the corresponding imaginary action-difference scales are $\xi_\pm$.
The symbols $D$, $P$, and $E$ retain their meanings as actions,
probabilities, and quasienergy gaps; $T$ is the physical timescale.
The model-specific definitions of the dimensionless scales are
given below.

An imaginary-time periodicity can generate a ladder of lifted
transition-point contours. Suppose that a primitive contour
contribution (or a coherent pair of contributions) is $\ell_0$,
that the successive actions differ by $2i\beta$, with $\beta>0$, and
that the ratio of successive signed weights is $\eta=\pm1$.
Then the ladder amplitude is
\begin{equation}
\mathcal A_{\rm ladd}=\sum_{n=0}^{\infty}
\ell_0(\eta e^{-2\beta})^n
=\frac{\ell_0}{1-\eta e^{-2\beta}}.
\label{eq:common-ladder-sum}
\end{equation}
In particular,
\bse
\begin{align}
\sum_{n=0}^{\infty}(-1)^ne^{-(2n+1)\beta}
&=\frac{1}{2\cosh \beta},\\
\sum_{n=0}^{\infty}e^{-(2n+1)\beta}
&=\frac{1}{2\sinh \beta}.
\end{align}
\ese
These are the alternating ($\eta=-1$) and nonalternating
($\eta=+1$) amplitude normalizations. The imaginary action
increment fixes the magnitude of the ratio, whereas the
local connection factors and oriented contour weights fix
its sign. For two primitive terms with the same strip period,
one may first add the terms coherently and then sum their
common ladder. This is the structure encountered in RZ, AE
and reduced DK2 below.

A related construction occurs for four interlaced families.
After removal of a common real phase, let $\ell_0$ denote the
first pair, $\eta r \ell_0^*$ the second pair, with $0<r<1$, and
$r^2$ the ratio between successive full cells. Then
\begin{align}
\mathcal A_{\rm ladd}
&=\sum_{n=0}^{\infty}r^{2n}(\ell_0+\eta r\ell_0^*)
\nonumber\\
&=\frac{\op{Re}\ell_0}{1-\eta r}
+i\frac{\op{Im}\ell_0}{1+\eta r}.
\label{eq:common-four-family-sum}
\end{align}
The real and imaginary quadratures are therefore normalized
by opposite geometric signs. Interchanging $\eta$ interchanges
the two normalizations, as realized by the CH and KNL models.

In the periodic contour series constructed below, the oriented weights of a primitive pair or cell are inherited under its imaginary-time translations; the relative signs follow from the local factors. The weights of a physical connection series are fixed globally by the active lifted contours. We compare the resulting periodic series or factorizations with the known exact probabilities model by model. Overall phases of amplitude representatives are immaterial for these comparisons.

\section{Landau-Majorana-St\"uckelberg-Zener model}
\label{sec:LMSZ}

We now specialize the general Hamiltonian
\eqref{eq:general-hamiltonian} to the LMSZ model,
\begin{equation}
\Omega(t)=\Omega_0,
\quad
\Delta(t)=B t,
\label{eq:LMSZ-model}
\end{equation}
where $\Omega_0>0$ and $B>0$; here $B$ is the detuning slope in physical time. The physical quasienergy sheet is fixed by requiring $E(t)>0$ on the real axis and is then continued analytically into the upper half-plane. The equation $E^2(t)=0$ has the two transition points
\begin{equation}
t_\pm=\pm i\frac{\Omega_0}{B}.
\end{equation}
For the real-time evolution from $-\infty$ to $+\infty$, the active upper-half-plane point is
\begin{equation}
t_c=t_+=i\frac{\Omega_0}{B}.
\end{equation}
The DDP integral is
\begin{equation}
D(t)=\int_0^tE(t')\,dt'.
\end{equation}
We choose the straight path $C_c:t=i(\Omega_0/B)u$, $0\leq u\leq1$,
from $t=0$ to $t_c$, continuing the branch for which
$E(t)>0$ on the real axis. Along this path,
$E(t)=\Omega_0\sqrt{1-u^2}$.
With $t=i(\Omega_0/B)u$, its value at the active point is
\be
D(t_c)
=i\frac{\Omega_0^2}{B}
\int_0^1\sqrt{1-u^2}\,du
=i\frac{\pi \Omega_0^2}{4B}.
\ee
The analytically continued nonadiabatic coupling defined in Sec.~\ref{sec:adiabatic-representation} is
\begin{equation}
g(t)=-\frac{\Omega_0 B}
{2\left(\Omega_0^2+B^2t^2\right)}.
\end{equation}
At $t_c$,
\begin{equation}
\op{Res}_{t=t_c}g(t)=\frac{i}{4},
\quad
\Gamma_c=4i\op{Res}_{t=t_c}g(t)=-1.
\end{equation}
The one-point DDP expression is
\begin{equation}
P_{\rm na}^{\LMSZ}
=\left|\Gamma_c e^{iD(t_c)}\right|^2
=\exp\left(-\frac{\pi \Omega_0^2}{2B}\right).
\label{eq:LMSZ-result}
\end{equation}
For evolution from $t=-\infty$ to $+\infty$, this is the transition probability between the asymptotic adiabatic branches, equivalently the survival probability in the same diabatic state. It is exact for the Hamiltonian convention in Eq.~\eqref{eq:general-hamiltonian}~\cite{Landau1932,Majorana1932,Stueckelberg1932,Zener1932,VitanovGarraway1996,GlasbrennerSchleich2023}.

\begin{figure}[tbph]
\centering
\includegraphics[width=0.40\columnwidth]{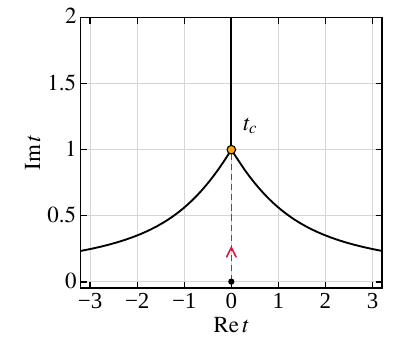}
\caption{LMSZ Stokes geometry for $\Omega_0=B=1$. The orange circle is the single active upper transition point $t_c=i$. The black level set connects the two asymptotic sides of the real-time problem; no additional finite quasienergy pole is present.
The red dashed segment is the phase-integration path $C_c$ from
$0$ to $t_c$; it is distinct from the black Stokes curve.
}
\label{fig:LMSZ}
\end{figure}

The Stokes curve through $t_c$ connects the two asymptotic sides of the real-time problem (Fig.~\ref{fig:LMSZ}). The simple pole of $g(t)$ at $t_c$ is already accounted for by $\Gamma_c$. There is no quasienergy pole and no additional endpoint contribution. 

\section{The first Demkov-Kunike (DK1) model}
\label{sec:limits}

The DK1 family is
\begin{equation}
\Omega(\tau)=\Omega_0\sech\tau,
\quad
\Delta(\tau)=\Delta_0+B\tanh\tau,
\quad
\tau=\frac{t}{T},
\label{eq:dk1-model}
\end{equation}
with gap
\begin{equation}
E_1(\tau)=
\sqrt{\Omega_0^2\sech^2\tau+(\Delta_0+B\tanh\tau)^2}.
\label{eq:dk1-gap}
\end{equation}
An early recovery of exact probabilities for some members of this family using generalized DDP was given in Ref.~\onlinecite{Suominen1992Thesis}. Unless stated otherwise, we take $T>0$, $\Omega_0>0$, $B>0$, and $\Delta_0\ge0$. Other signs can be related by time reversal, diabatic-state relabeling, or analytic continuation. The exact probabilities extend continuously to the threshold values discussed below.

\subsection{Rosen-Zener model}
\label{sec:rz}

\begin{figure}[tbph]
\centering
\includegraphics[width=0.40\columnwidth]{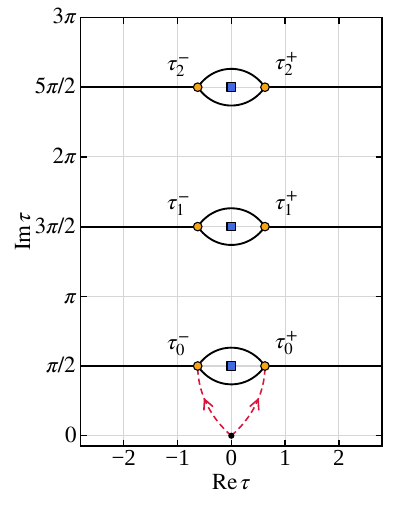}
\caption{Rosen-Zener Stokes structure for $(\Omega_0,\Delta_0)=(0.6,0.9)$. Orange circles and blue squares mark the first three transition-point pairs and intervening poles. The red paths reach the nearest pair through opposite continuations around the pole, giving $D_0^+-D_0^-=\pi T\Omega_0$.}
\label{fig:RZ}
\end{figure}

For $B=0$,
\be
\Omega(\tau)=\Omega_0\sech\tau,\quad
\Delta(\tau)=\Delta_0, \quad
E_{\rm RZ}(\tau)=\sqrt{\Delta_0^2+\Omega_0^2\sech^2\tau}.
\label{eq:RZ_model}
\ee
For $\Delta_0,\Omega_0>0$, the transition points and intervening quasienergy poles are
\bse
\begin{align}
\tau_k^\pm
&=\pm\arsinh(\Omega_0/\Delta_0)+i\pi\left(k+\frac12\right),
\label{eq:RZ_transition_points}\\
p_k&=i\pi\left(k+\frac12\right),
\quad k=0,1,\ldots .
\label{eq:RZ_poles}
\end{align}
\ese
The two contours reach $\tau_k^\pm$ on opposite sides of $p_k$. For the nearest pair, the dual constant-real-phase cycles intersect the physical real axis once with equal orientation (Appendix~\ref{app:rz}); thus $n_0^+=n_0^-=1$ in the upward convention. The asymptotic gap and the pole residue determine the phase integrals (Appendix~\ref{app:rz}):
\bse
\begin{align}
D_k^\pm
&=\pm\frac{\pi T\Omega_0}{2}
+i(2k+1)\frac{\pi T\Delta_0}{2},
\label{eq:RZ_Dk}\\
\Gamma_k^+&=-\Gamma_k^-=(-1)^{k+1}.
\label{eq:RZ_Gamma}
\end{align}
\ese
Let $\mathcal A_k^{\rm RZ}$ denote the sum of the two terms associated with the reflection-related transition points $\tau_k^+$ and $\tau_k^-$. Writing $\phi=\pi T\Omega_0/2$ and $\beta=\pi T\Delta_0/2$, Eqs.~\eqref{eq:RZ_Dk}
and \eqref{eq:RZ_Gamma} give
\begin{equation}
\mathcal A_k^{\rm RZ}
\equiv \Gamma_k^+e^{iD_k^+}+\Gamma_k^-e^{iD_k^-}
=-2i(-1)^k e^{-(2k+1)\beta}\sin \phi.
\label{eq:RZ_Ak}
\end{equation}
For $\beta>0$, summing the geometric series with ratio $-e^{-2\beta}$ (Appendix~\ref{app:contours}) gives the resummed contour amplitude:
\begin{equation}
\mathcal A_{\rm ladd}^{\rm RZ}
=\sum_{k=0}^{\infty}\mathcal A_k^{\rm RZ}
=-2i e^{-\beta}\sin \phi\sum_{k=0}^{\infty}(-e^{-2\beta})^k
=-\frac{2i e^{-\beta}\sin \phi}{1+e^{-2\beta}}
=-i\frac{\sin \phi}{\cosh \beta}.
\label{eq:RZ_A_ladder}
\end{equation}
Its modulus squared reproduces the exact transition probability~\cite{RosenZener1932,Suominen1992Thesis}
\begin{equation}
P_{\rm na}^{\rm RZ}
=
\sin^2\!\left(\frac{\pi T\Omega_0}{2}\right)
\sech^2\!\left(\frac{\pi T\Delta_0}{2}\right).
\label{eq:RZ_probability}
\end{equation}
The alternating strip contributions generate the factor $1/\cosh \beta$ and the opposite local signs give the sine interference in Eq.~\eqref{eq:RZ_Ak}; Fig.~\ref{fig:RZ} displays the corresponding geometry.

At resonance the finite transition points escape to the asymptotic ends. The Hamiltonian is proportional to $\sigma_x$ at all times, so its time-independent eigenvectors define conserved adiabatic channels. The diabatic transfer probability is the continuous limit
\begin{equation}
P_d^{\rm RZ}(\Delta_0=0)
=\lim_{\Delta_0\to0^+}P_{\rm na}^{\rm RZ}(\Delta_0)
=\sin^2\!\left(\frac{\pi T\Omega_0}{2}\right).
\label{eq:RZ_resonant}
\end{equation}

\subsection{Allen-Eberly model}
\label{sec:ae}

\begin{figure}[tbph]
\centering
\begin{tabular}{cc}
\includegraphics[width=0.40\columnwidth]{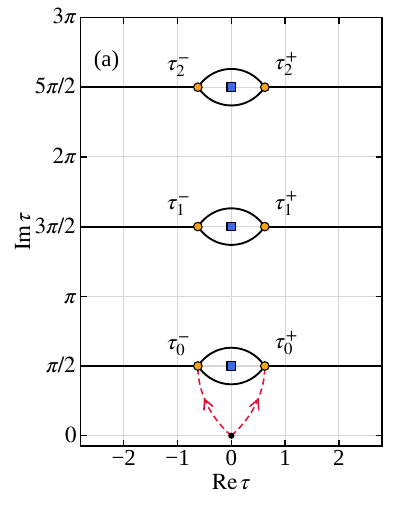} &
\includegraphics[width=0.40\columnwidth]{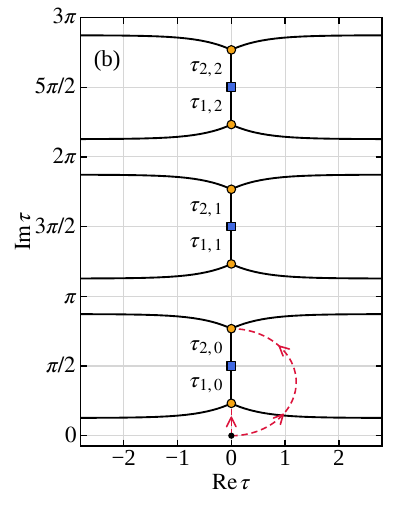}
\end{tabular}
\caption{Allen-Eberly Stokes structure for
(a) $\Omega_0>B$, with $(\Omega_0,B)=(0.6,0.5)$, and
(b) $\Omega_0<B$, with $(\Omega_0,B)=(0.6,0.9)$.
Orange circles and blue squares mark the transition
points and quasienergy poles, respectively.
The red dashed curves denote the phase-integration paths.
In panel (a), the transition points are distributed
symmetrically on either side of the imaginary axis,
as in the Rosen-Zener model, whereas in panel (b)
they lie on the imaginary axis, on opposite sides
of the quasienergy poles.}

\label{fig:AE}
\end{figure}

For $\Delta_0=0$,
\begin{equation}
\Omega(\tau)=\Omega_0\sech\tau,\quad
\Delta(\tau)=B\tanh\tau,
\label{eq:AE_model}
\end{equation}
and for $\Omega_0>B$ we set $q=\sqrt{\Omega_0^2-B^2}$. The transition points and poles are
\bse
\begin{align}
\tau_k^\pm
&=\pm\arcosh(\Omega_0/B)+i\pi\left(k+\frac12\right),
\label{eq:AE_transition_points}\\
p_k&=i\pi\left(k+\frac12\right),
\quad k=0,1,\ldots .
\label{eq:AE_poles}
\end{align}
\ese
The AE quasienergy $E_{\rm AE}(\tau)=\sqrt{B^2+(\Omega_0^2-B^2)\sech^2\tau}$ is the RZ quasienergy with the replacements $\Delta_0\mapsto B$ and $\Omega_0\mapsto q$. The two nearest sectors thus have the same unit intersection numbers as in RZ. The common contour derivation in Appendix~\ref{app:ae} gives
\bse
\begin{align}
D_k^\pm
&=\pm\frac{\pi Tq}{2}
+i(2k+1)\frac{\pi TB}{2},
\label{eq:AE_Dk}\\
\Gamma_k^+&=\Gamma_k^-=(-1)^{k+1}.
\label{eq:AE_Gamma}
\end{align}\ese
The equal local factors give cosine interference. With $\phi=\pi Tq/2$ and $\beta=\pi TB/2$, the paired terms and their geometric sum are
\bse
\begin{align}
\mathcal A_k^{\rm AE}
&\equiv \Gamma_k^+e^{iD_k^+}
  +\Gamma_k^-e^{iD_k^-}
=-2(-1)^k e^{-(2k+1)\beta}\cos \phi,
\label{eq:AE_Ak}\\
\mathcal A_{\rm ladd}^{\rm AE}
&=\sum_{k=0}^{\infty}\mathcal A_k^{\rm AE}
=-2e^{-\beta}\cos \phi\sum_{k=0}^{\infty}(-e^{-2\beta})^k
=-\frac{\cos \phi}{\cosh \beta}.
\label{eq:AE_A_ladder}
\end{align}
\ese
The modulus squared reproduces the exact adiabatic-branch transition probability~\cite{AllenEberly1975,Suominen1992Thesis}
\begin{equation}
P_{\rm na}^{\rm AE}
=
\cos^2\!\left(\frac{\pi T}{2}\sqrt{\Omega_0^2-B^2}\right)
\sech^2\!\left(\frac{\pi TB}{2}\right).
\label{eq:AE_probability}
\end{equation}
Since $\Delta(-\infty)=-B$ and $\Delta(+\infty)=B$, this is survival in the same diabatic state; diabatic transfer is $1-P_{\rm na}^{\rm AE}$. 
Figure~\ref{fig:AE}(a) shows the Stokes structure for
$\Omega_0>B$. Although the quasienergy geometry is the same
as in the Rosen-Zener model, the equal signs of the
local connection factors produce cosine rather than
sine interference.

For $\Omega_0<B$, put $q_0=\sqrt{B^2-\Omega_0^2}$ and
$\vartheta=\arcsin(\Omega_0/B)$.
The transition points move onto the imaginary axis,
with the nearest pair located at $\tau_1=i\vartheta$
and $\tau_2=i(\pi-\vartheta)$, on opposite sides of the
pole at $i\pi/2$, as shown in Fig.~\ref{fig:AE}(b).
Their actions (Appendix~\ref{app:ae}) are
\begin{equation}
D_1=\frac{i\pi T}{2}(B-q_0),\quad D_2=\frac{i\pi T}{2}(B+q_0).
\label{eq:AE_subthreshold_actions}
\end{equation}
In contrast to the regime $\Omega_0>B$, both phase integrals
are purely imaginary. The two contributions have
equal local connection factors but different
exponential suppression factors. Their coherent sum
therefore produces a hyperbolic cosine instead of
a trigonometric cosine, yielding
\begin{equation}
P_{\rm na}^{\rm AE}
=\cosh^2\!\left(\frac{\pi T}{2}\sqrt{B^2-\Omega_0^2}\right)
\sech^2\!\left(\frac{\pi TB}{2}\right).
\label{eq:AE_subthreshold_probability}
\end{equation}
This is the analytic continuation of
Eq.~\eqref{eq:AE_probability} into the regime $\Omega_0<B$.

At $\Omega_0=B$, the gap is constant, $E_{\rm AE}(\tau)=B$, and $\theta'(\tau)=-\sech\tau$. In the instantaneous eigenbasis ordered as $(\nu_+,\nu_-)$, before removal of the dynamical phases, the dimensionless Hamiltonian generating evolution in $\tau$ is
\begin{equation*}
\widetilde H(\tau)=\frac12\left[TB\,\sigma_z+\sech\tau\,\sigma_y\right].
\end{equation*}
A constant rotation about the $z$ axis maps this system onto the Rosen-Zener model with pulse area $\pi$. Consequently,
\begin{equation}
P_{\rm na}^{\rm AE}(\Omega_0=B)
=
\sech^2\!\left(\frac{\pi TB}{2}\right).
\label{eq:AE_threshold}
\end{equation}
This equivalence explains the exact threshold
probability directly through the eigenvector rotation,
even though the transition points have coalesced
with the quasienergy poles and all these singularities
have disappeared from the quasienergy function.

\subsection{Bambini-Berman model}
\label{sec:bb}

The Bambini-Berman model is the $\Delta_0=B$ limit of DK1,
\begin{equation}
\Omega(\tau)=\Omega_0\sech\tau,
\quad
\Delta(\tau)=B(1+\tanh\tau),
\label{eq:bb-model}
\end{equation}
with $\Omega_0,B>0$ and $E_{\rm BB}(\tau)=E_1(\tau)|_{\Delta_0=B}$. Unlike the preceding models, the initial
quasienergy gap vanishes. Moreover, the ratio
$\Omega(\tau)/\Delta(\tau)=(\Omega_0/B)e^{-\tau}$ diverges as
$\tau\to-\infty$. Consequently, the limiting adiabatic
states are equal superpositions of the diabatic states,
even though the Hamiltonian itself vanishes at this
endpoint. At the final endpoint, the coupling vanishes
and the detuning tends to $2B$. The limiting eigenstates
are therefore
\bse
\begin{align}
|\nu_\pm(-\infty)\rangle
&=\frac{|1\rangle\pm|2\rangle}{\sqrt2},
\\
|\nu_+(+\infty)\rangle&=|2\rangle,
\quad
|\nu_-(+\infty)\rangle=|1\rangle .
\end{align}
\ese
For a system initially in $|1\rangle$, both adiabatic
channels are initially populated and the amplitude in
$|2\rangle$ at the end of the interaction is
$(\mathcal S_{++}+\mathcal S_{+-})/\sqrt2$, up to a common phase, where $\mathcal S_{\alpha\beta}\equiv(\mathcal S_{\rm ad})_{\alpha\beta}$ in the ordered basis $(\nu_+,\nu_-)$.
By unitarity, the diabatic transition probability is
\begin{equation}
P_d^{\rm BB}
=
\frac12\left[1+\op{Re}C_{\rm BB}\right],
\quad
C_{\rm BB}=2\mathcal S_{++}\mathcal S_{+-}^* .
\label{eq:bb-endpoint-coherence}
\end{equation}
Thus the physical BB probability is determined by the real endpoint coherence, rather than by the modulus squared of a single adiabatic transition amplitude.

\begin{figure}[tbph]
\centering
\begin{tabular}{cc}
\includegraphics[width=0.40\columnwidth]{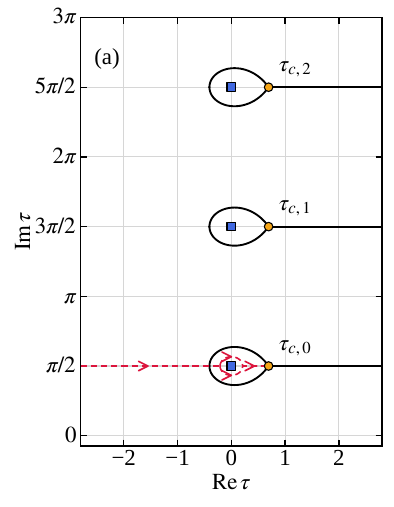}&
\includegraphics[width=0.40\columnwidth]{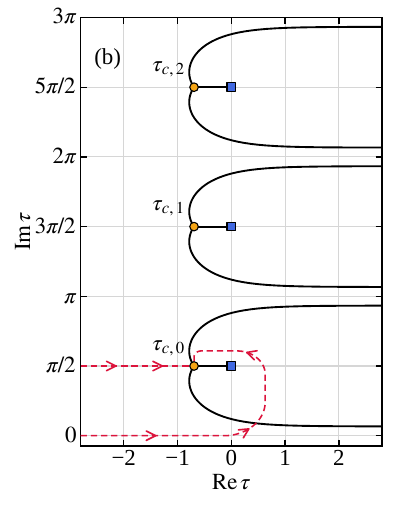}
\end{tabular}
\caption{Bambini-Berman Stokes structure for
(a) $\Omega_0>B$, with $(\Omega_0,B)=(1.0,0.5)$, and
(b) $\Omega_0<B$, with $(\Omega_0,B)=(0.5,1.0)$.
Orange circles and blue squares mark the transition points
and poles, respectively. The red dashed paths originate
at the degenerate initial endpoint $\tau=-\infty$.
In panel (a), the two paths reach the same transition point
by passing on opposite sides of the pole. In panel (b),
one path reaches the point directly from the left,
whereas the other differs by a cycle around the pole.
The relative phase increment is real in (a) and
purely imaginary in (b).}
\label{fig:bb-stokes}
\end{figure}

The coordinate $x=e^\tau$ is particularly convenient
because the degenerate initial endpoint maps to $x=0$,
where the quasienergy differential is regular:
\begin{equation}
E_{\rm BB}(\tau)\,d\tau
=
2\frac{\sqrt{\Omega_0^2+B^2x^2}}{1+x^2}\,dx.
\label{eq:bb-x-data}
\end{equation}
We choose the phase reference
$D(\tau)=T\int_{-\infty}^{\tau}E_{\rm BB}(u)\,du$
so that both initial components start with the same
propagation-phase reference. In the complex $\tau$
plane the transition points and poles are
\begin{equation}
\tau_{c,k}=\ln(\Omega_0/B)+i\pi\left(k+\frac12\right),
\quad
p_k=i\pi\left(k+\frac12\right),
\end{equation}
where $k=0,1,\ldots$. There is only one finite transition
point in each strip of height $i\pi$. For $\Omega_0>B$, it lies
to the right of the pole, whereas for $\Omega_0<B$ it lies to
the left, as illustrated in Fig.~\ref{fig:bb-stokes}.

For $\Omega_0>B$, the two paths in Fig.~\ref{fig:bb-stokes}(a)
reach the same transition point but have different
actions because of the pole between that point and
the initial endpoint. The calculation in
Appendix~\ref{app:bb} gives
\bse
\begin{align}
D_{k,\pm}
&=\pm\phi+i(2k+1)\beta,
\\
\phi&=\pi T\sqrt{\Omega_0^2-B^2},
\quad
\beta=\pi TB.
\label{eq:bb-actions-main}
\end{align}
\ese
Both paths have the same local factor,
$\Gamma_k=(-1)^{k+1}$, since they terminate at the
same transition point. The paired contour contribution
in strip $k$ is therefore
\begin{equation}
C_k\equiv\Gamma_k\bigl(e^{iD_{k,+}}
+e^{iD_{k,-}}\bigr)
=-2(-1)^k e^{-(2k+1)\beta}\cos\phi.
\end{equation}
The phase and suppression scales are twice those of
AE, but the origin of the two contributions is
different: here it is the two continuations around
a pole, not two distinct transition points.
The sum over the periodically repeated strips is
\begin{equation}
\sum_{k=0}^{\infty}C_k
=-2e^{-\beta}\cos\phi\sum_{k=0}^{\infty}(-e^{-2\beta})^k
=-\frac{\cos\phi}{\cosh \beta}.
\label{eq:bb-coherence-sum}
\end{equation}
Comparison with the known Bambini-Berman solution~\cite{BambiniBerman1981} identifies this sum with $\op{Re}C_{\rm BB}$. The endpoint projection in Eq.~\eqref{eq:bb-endpoint-coherence} then reproduces the exact diabatic transfer probability,
\begin{equation}
P_d^{\rm BB}
=\frac12\left[
1-\frac{\cos\!\left(\pi T\sqrt{\Omega_0^2-B^2}\right)}
{\cosh(\pi TB)}
\right].
\label{eq:bb-probability}
\end{equation}
The first strip alone gives the leading correction
$-e^{-\pi TB}\cos[\pi T\sqrt{\Omega_0^2-B^2}]$ to the
background of $1/2$.

For $\Omega_0<B$, put $q_0=\sqrt{B^2-\Omega_0^2}$. The turning point
is now encountered before the pole when approaching
from the left along the horizontal line
$\op{Im}\tau=\pi/2$. As shown in Fig.~\ref{fig:bb-stokes}(b),
the two contour classes can be represented by a
direct path to the transition point and a path
differing from it by a pole cycle.
The first-strip actions are
\begin{equation}
D_{0,\pm}=i\pi T(B\pm q_0).
\label{eq:bb-subthreshold-actions}
\end{equation}
The actions are both purely imaginary and differ
in their suppression factors rather than their
oscillatory phases. Analytic continuation of the
contour sum gives
\begin{equation}
P_d^{\rm BB}
=\frac12\left[
1-\frac{\cosh\!\left(\pi T\sqrt{B^2-\Omega_0^2}\right)}
{\cosh(\pi TB)}
\right].
\label{eq:bb-subthreshold-probability}
\end{equation}

At $\Omega_0=B$ each transition point collides with its
neighboring pole. In contrast to AE, the quasienergy
does not become regular at the collision:
$E_{\rm BB}^2(\tau)\sim2B^2/(\tau-p_k)$, so an
inverse-square-root singularity remains. The
probability is continuous through the threshold,
\begin{equation}
P_d^{\rm BB}(\Omega_0=B)
=
\frac12\left[1-\sech(\pi TB)\right].
\label{eq:bb-threshold}
\end{equation}

A characteristic feature of BB is that for fixed
$\Omega_0,B>0$, $P_d^{\rm BB}\to1/2$ as $T\to\infty$,
irrespective of whether $\Omega_0$ exceeds $B$.
In the adiabatic limit the two initially populated
channels evolve independently and carry equal
populations to the final diabatic states.
It is the deviation from $1/2$, not the probability
itself, that is exponentially small. This explains
why the endpoint projection and the coherence
between the adiabatic channels are essential
in this model.

\subsection{Full DK1 model}
\label{sec:dk1full}

For the full DK1 model,
\begin{equation}
\Omega(\tau)=\Omega_0\sech\tau,\quad
\Delta(\tau)=\Delta_0+B\tanh\tau,
\label{eq:full_DK1_model}
\end{equation}
we take $\Omega_0,B,\Delta_0>0$ and initially assume $\Delta_0\neq B$ and $\Omega_0 \neq B$. The asymptotic gaps are
\begin{equation}
E_-=|\Delta_0-B|,
\quad
E_+=\Delta_0+B.
\end{equation}

\subsubsection{Transition-point geometry and exact benchmark}

\begin{figure}[tbph]
\centering
\begin{tabular}{ccc}
\includegraphics[width=0.33\columnwidth]{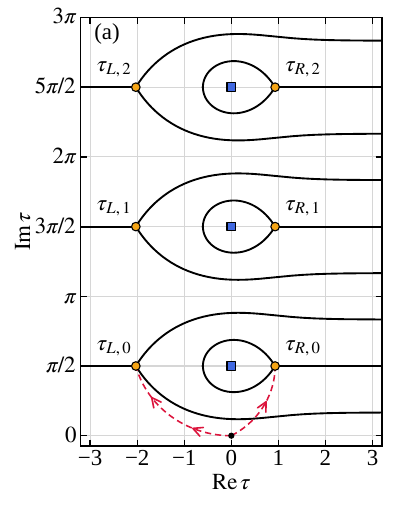}&
\includegraphics[width=0.33\columnwidth]{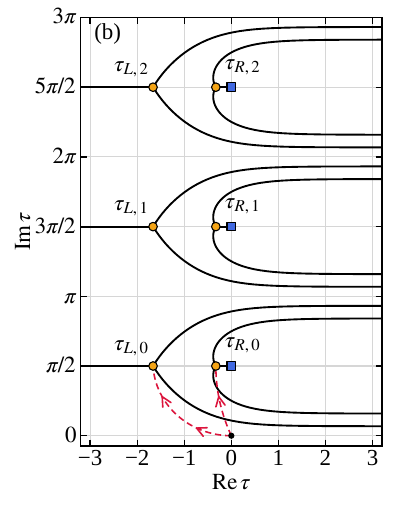}&
\includegraphics[width=0.33\columnwidth]{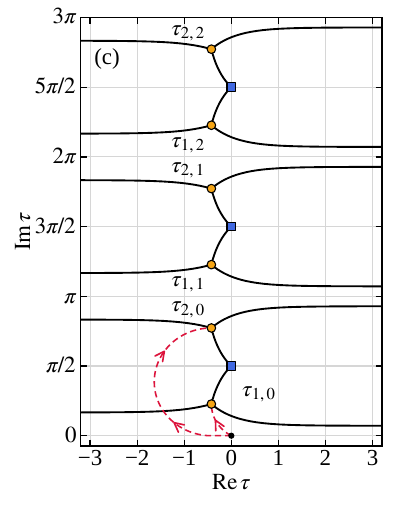}
\end{tabular}
\caption{Full-DK1 Stokes structure for
(a) $\Omega_0>B$, $(\Omega_0,B,\Delta_0)=(0.4,0.2,0.1)$;
(b) $\Omega_0<B$ and $\Omega_0^2+\Delta_0^2>B^2$, $(\Omega_0,B,\Delta_0)=(0.4,0.5,0.38)$;
(c) $\Omega_0^2+\Delta_0^2<B^2$, $(\Omega_0,B,\Delta_0)=(0.3,0.5,0.2)$.
Orange circles and blue squares mark the transition points
and poles, respectively. In (a) the transition points lie
on opposite sides of the pole, in (b) both lie to its left,
and in (c) they lie at different imaginary times.
Black curves are Stokes curves and red dashed paths are
representative phase-integration contours. In (c) the path
to the upper point uses continuation through the left
asymptotic region.}
\label{fig:full_DK1}
\end{figure}

In the complex-time plane, the transition points satisfy
\begin{equation}
(B^2-\Omega_0^2)\tanh^2\tau+2\Delta_0B\tanh\tau+\Delta_0^2+\Omega_0^2=0,
\end{equation}
with periodic solutions
\begin{equation}
\tau_k^\pm=\artanh\!\left[
\frac{-\Delta_0B\pm \Omega_0\sqrt{\Delta_0^2+\Omega_0^2-B^2}}{B^2-\Omega_0^2}
\right]+i\pi k,\qquad k=0,1,\ldots .
\end{equation}
The branches of $\artanh$ are chosen so that $0<\op{Im}\tau_0^\pm<\pi$.
The geometry is richer than in the previous special cases (RZ, AE, BB) of the DK1 model because,
apart from the change at $\Omega_0=B$, the discriminant
$\Omega_0^2+\Delta_0^2-B^2$ can also change sign. Figure~\ref{fig:full_DK1}
illustrates three distinct arrangements of the two transition
points in the first strip $0<\op{Im}\tau<\pi$:
\begin{itemize}
\item For $\Omega_0>B$, the points lie on opposite sides of the common
pole $p_0=i\pi/2$, both at $\op{Im}\tau=\pi/2$.
\item For $\Omega_0<B$ and $\Omega_0^2+\Delta_0^2>B^2$, both points lie to the left
of the pole, still on the line $\op{Im}\tau=\pi/2$.
\item For $\Omega_0^2+\Delta_0^2<B^2$, the points have the same negative real
part, with $\tau_2=\tau_1^*+i\pi$ and
$0<\op{Im}\tau_1<\pi/2<\op{Im}\tau_2<\pi$.
\end{itemize}
The transition-point patterns repeat periodically under translations by $i\pi$.
The distinction between the last two configurations becomes
important when interpreting the analytic continuation of the
contour actions below $\Omega_0=B$.

For comparison, the exact diabatic probability is~\cite{DemkovKunike1969,SuominenGarraway1992,Zlatanov2017}
\begin{equation}
P_d^{\rm DK1}
=
\frac{\cosh(\pi TB)-\cos(\pi Tq)}
{\cosh(\pi TB)+\cosh(\pi T\Delta_0)},
\quad
q=\sqrt{\Omega_0^2-B^2}.
\end{equation}
For $B>\Delta_0$ the asymptotic diabatic levels exchange their adiabatic labels, whereas for $\Delta_0>B$ they do not. Thus the adiabatic-branch transition probability is
\begin{equation}
P_{\rm na}^{\rm DK1}
=
\begin{cases}
\dfrac{\cosh(\pi T\Delta_0)+\cos(\pi Tq)}
{\cosh(\pi TB)+\cosh(\pi T\Delta_0)},& B>\Delta_0,\\[8pt]
\dfrac{\cosh(\pi TB)-\cos(\pi Tq)}
{\cosh(\pi T\Delta_0)+\cosh(\pi TB)},& \Delta_0>B.
\end{cases}
\label{eq:full_DK1_exact_Pna}
\end{equation}

\subsubsection{Above threshold: DDP pair and the exact normalization}

For $\Omega_0>B$, the contour invariants obtained in Appendix~\ref{app:dk1full} are
\begin{equation}
D_L=\delta-\phi+i\beta_-,
\quad
D_R=\delta+\phi+i\beta_+,
\end{equation}
where
\begin{equation}
\beta_-=\frac{\pi T}{2}|\Delta_0-B|,
\quad
\beta_+=\frac{\pi T}{2}(\Delta_0+B),
\quad
\phi=\frac{\pi T}{2}\sqrt{\Omega_0^2-B^2}.
\end{equation}
The endpoint scales $\beta_-$ and $\beta_+$ are defined on both sides of the threshold. For $\Omega_0>B$, the continuation of the equally oriented unit-weight sectors from AE ($B>\Delta_0$) and RZ ($\Delta_0>B$) gives the relative sign from the local residues in Appendix~\ref{app:dk1full}:
\begin{equation}
\sigma=\frac{n_R\Gamma_R}{n_L\Gamma_L}
=
\begin{cases}
+1,&B>\Delta_0,\\
-1,&\Delta_0>B.
\end{cases}
\end{equation}
Up to a common sign, the sum of the two DDP contributions from the two lowest transition points and its modulus squared are
\bse
\begin{align}
\mathcal A_{\rm pair}^{\rm DK1}
&=e^{i\delta}\left(e^{-\beta_--i\phi}
+\sigma e^{-\beta_++i\phi}\right),\\
P_{\rm pair}^{\rm DK1}
&=e^{-2\beta_-}+e^{-2\beta_+}
+2\sigma e^{-(\beta_-+\beta_+)}\cos(2\phi) .
\label{eq:full_DK1_pair_probability}
\end{align}
\ese
For fixed $\Delta_0>0$ and large $T$, $\beta_-<\beta_+$, so
the first term gives the dominant exponential. 
The paired expression also retains the interference between the two transition points.

Comparison with the known exact probability in
Eq.~\eqref{eq:full_DK1_exact_Pna} gives the central
normalization identity
\begin{equation}
P_{\rm na}^{\rm DK1}
=\frac{P_{\rm pair}^{\rm DK1}}
{(1+e^{-2\beta_-})(1+e^{-2\beta_+})}.
\label{eq:full_DK1_exact_normalization}
\end{equation}
Thus the two-point DDP probability supplies the numerator,
while the two asymptotic regions supply distinct endpoint
normalizations. Appendix~\ref{app:dk1full} verifies the
identity algebraically and gives an equivalent unitary
three-matrix representation.

For the two periodic families, continuing the contours
through their respective asymptotic regions gives
\begin{equation}
D_{L,n}=D_L+2in\beta_-,\quad
D_{R,n}=D_R+2in\beta_+,\quad n=0,1,\ldots .
\label{eq:full_DK1_strip_actions}
\end{equation}
The local factors alternate because $\Omega(\tau+i\pi)
=-\Omega(\tau)$ and $\Delta(\tau+i\pi)=\Delta(\tau)$.
Independent geometric summation of the two periodic families yields
\begin{equation}
\mathcal A_{\rm sum}^{\rm DK1}
=e^{i\delta}\left[
\frac{e^{-\beta_--i\phi}}{1+e^{-2\beta_-}}
+\sigma\frac{e^{-\beta_++i\phi}}{1+e^{-2\beta_+}}
\right].
\label{eq:full_DK1_independent_sum}
\end{equation}
Unlike the RZ and AE cases, the two amplitude denominators
are unequal. Squaring this independent sum does not reproduce
the probability in Eq.~\eqref{eq:full_DK1_exact_normalization}.
The discrepancy for the independent sum
$P_{\rm sum}^{\rm DK1}=|\mathcal A_{\rm sum}^{\rm DK1}|^2$
is
\begin{equation}
P_{\rm na}^{\rm DK1}-P_{\rm sum}^{\rm DK1}
=\frac{(e^{-2\beta_-}-e^{-2\beta_+})^2}
{(1+e^{-2\beta_-})^2(1+e^{-2\beta_+})^2}.
\label{eq:full_DK1_sum_deficit}
\end{equation}
It is independent of the interference phase and vanishes
when $\beta_-=\beta_+$, as in the RZ and AE limits.

Expanding the two distinct endpoint factors, for
$\beta_-,\beta_+>0$, gives
\begin{equation}
P_{\rm na}^{\rm DK1}=P_{\rm pair}^{\rm DK1}
\sum_{m,n=0}^{\infty}
(-1)^{m+n}e^{-2m\beta_--2n\beta_+}.
\label{eq:full_DK1_double_sum}
\end{equation}
The two summation indices label the two distinct endpoint periods in this expansion of the exact probability.

\subsubsection{Below threshold: contour actions and scalar factorization}

For $\Omega_0<B$, put $q_0=\sqrt{B^2-\Omega_0^2}$ and $\xi_0=\pi Tq_0/2$.
Although the pole now gives purely imaginary phase increments,
the contour geometry also depends on whether $\Delta_0$ is larger or
smaller than $q_0$. For $\Delta_0>q_0$ [Fig.~\ref{fig:full_DK1}(b)],
the contours to the two horizontally separated transition
points have actions
\begin{equation}
D_L=\delta_b+i\beta_-,\quad
D_R=\delta_b+i(\beta_+-2\xi_0),
\label{eq:full_DK1_subthreshold_actions}
\end{equation}
with a common real phase $\delta_b$. For $\Delta_0<q_0$
[Fig.~\ref{fig:full_DK1}(c)], the action to the lower point and
the action to the upper point continued through the left
asymptotic region are
\begin{equation}
D_1=\delta_c+i\varkappa,\quad
D_2^{(L)}=\delta_c+i(2\beta_--\varkappa),\quad
\varkappa=\frac{\pi T}{2}(B-q_0).
\label{eq:full_DK1_split_actions}
\end{equation}
Here $\delta_c$ is real. These actions follow from the
cut and endpoint periods derived in Appendix~\ref{app:dk1full}.
Thus, the imaginary parts of the primitive actions need not
remain equal to the original $\beta_-$ and $\beta_+$
when the transition points change their arrangement.

The known exact scalar probability has a continuous
factorization in both subthreshold geometries.
Analytically continuing the numerator of
Eq.~\eqref{eq:full_DK1_exact_normalization},
using $\cos(2\phi)\to\cosh(2\xi_0)$ and retaining $\sigma$ as
the sign that selects the corresponding exact branch, gives
\begin{equation}
P_{\rm na}^{\rm DK1}
=
\frac{
(e^{-\beta_-}+\sigma e^{-\beta_++2\xi_0})
(e^{-\beta_-}+\sigma e^{-\beta_+-2\xi_0})
}{
(1+e^{-2\beta_-})(1+e^{-2\beta_+})
}.
\label{eq:full_DK1_subthreshold_prob}
\end{equation}
The scalar numerator is a product of two real factors.
It is the continuation of the above-threshold probability
numerator, distinct from the modulus squared of the actual
subthreshold DDP pair with actions
\eqref{eq:full_DK1_subthreshold_actions} or
\eqref{eq:full_DK1_split_actions}. The alternating double
geometric expansion retains the same endpoint factors,
with this scalar numerator as its prefactor.

The change in the geometry at $\Delta_0=q_0$ has a direct
manifestation in the adiabatic asymptotics. For $B>\Delta_0$ and
$\Omega_0<B$, the denominator of the exact probability is dominated
by $\cosh(\pi TB)$, whereas the numerator contains competing
terms $\cosh(\pi T\Delta_0)$ and $\cosh(\pi Tq_0)$. Hence, for fixed
parameters,
\begin{equation}
P_{\rm na}^{\rm DK1}\sim
\begin{cases}
e^{-\pi T(B-\Delta_0)}, & \Delta_0>q_0,\\
2e^{-\pi T(B-\Delta_0)}, & \Delta_0=q_0,\\
e^{-\pi T(B-q_0)}, & \Delta_0<q_0,
\end{cases}
\quad (T\to\infty).
\label{eq:full_DK1_subthreshold_asymptotics}
\end{equation}
Away from the coalescence, the dominant exponent is twice
the smaller imaginary action in
Eqs.~\eqref{eq:full_DK1_subthreshold_actions}
and~\eqref{eq:full_DK1_split_actions}, respectively.
For $\Delta_0>B$ there is no real diabatic crossing; the leading
exponential is $e^{-\pi T(\Delta_0-B)}$.

\subsubsection{Critical boundaries and limiting models}

There are therefore three distinct critical boundaries:
$\Delta_0=B$, where the initial gap closes and the BB endpoint
projection is required; $\Omega_0=B$, where the quasienergy pole
becomes an inverse-square-root singularity (for $\Delta_0>0$);
and $\Omega_0^2+\Delta_0^2=B^2$, where the two zeros of $E_1^2$
coalesce into a double zero. At the latter boundary the
gap has a linear zero, and separate simple-transition-point
connection factors cannot be applied at the coalescence.
The exact probability remains smooth across this boundary,
even though the leading adiabatic exponential changes its
dependence on the parameters.

In the RZ ($B\to0$) and AE ($\Delta_0\to0$) limits the two
endpoint periods coincide, whereas the BB limit ($\Delta_0=B$)
requires the endpoint projection discussed above.
Appendix~\ref{app:dk1full} summarizes these reductions.

\section{Carroll-Hioe model}
\label{sec:hc}

\begin{figure}[tbph]
\centering
\begin{tabular}{cc}
\includegraphics[width=0.40\columnwidth]{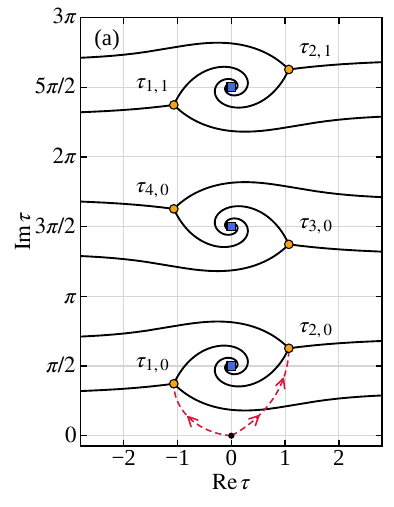}&
\includegraphics[width=0.40\columnwidth]{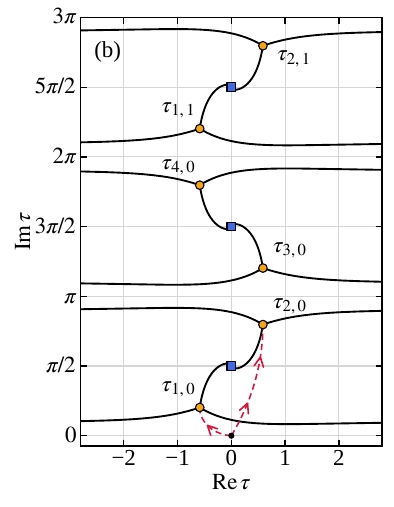}
\end{tabular}
\caption{Carroll-Hioe Stokes geometry for
(a) $\Omega_0>B$, with $(\Omega_0,B,S)=(0.75,0.50,0.25)$, and
(b) $\Omega_0<B$, with $(\Omega_0,B,S)=(0.35,0.50,0.25)$.
Orange circles and blue squares mark the four interlaced
$2\pi i$-periodic families of transition points and
the quasienergy poles, respectively.
The black Stokes curves spiral toward the poles, with
opposite winding senses around successive poles.
The varying pitch of the spirals reflects the changing
ratio of the real and imaginary parts of the pole residue.
Red dashed paths denote representative phase-integration
contours to the first pair of transition points.}
\label{fig:Hioe_Carroll}
\end{figure}

The Carroll-Hioe model~\cite{HioeCarroll1985,HioeCarrollJOSAB1985,CarrollHioe1986} is
\be\label{eq:HC_model}
\Omega(\tau)=\Omega_0\sech\tau, \quad \Delta(\tau) =B\tanh\tau+S\sech\tau,
\ee
with $\Omega_0,B>0$ and $S\in\mathbb R$. It contains the real diabatic crossing $\tau_0=-\arsinh(S/B)$. Figure~\ref{fig:Hioe_Carroll} shows how the four interlaced transition-point families are organized around successive quasienergy poles.

Choose
\begin{equation}
\zeta=\arsinh\!\left(\frac{-S+i\Omega_0}{B}\right)=x+iy,
\quad 0<y\le\frac{\pi}{2}.
\end{equation}
Equality $y=\pi/2$ occurs in the Allen-Eberly limit
$S=0$, $\Omega_0\ge B$. The ordering with distinct imaginary parts used
below assumes $0<y<\pi/2$; the equality case follows by
continuity. The point $S=0$, $\Omega_0=B$ is the constant-gap AE threshold of Eq.~\eqref{eq:AE_threshold}.
The four upper-half-plane families are
\bse
\begin{align}
\tau_{1,n}&=\zeta+2\pi in,
\label{eq:HC_family_1}\\
\tau_{2,n}&=-\zeta+i\pi+2\pi in,\\
\tau_{3,n}&=-\zeta^*+i\pi+2\pi in,\\
\tau_{4,n}&=\zeta^*+2\pi i(n+1),
\quad n=0,1,\ldots .
\label{eq:HC_family_4}
\end{align}
\ese
The pairs $(1,2)$ and $(3,4)$ occupy the lower and upper halves of each $2\pi i$ cell.

Define the dimensionless complex pole scale
\be
\lambda_T=T\sqrt{\Omega_0^2+(S+iB)^2}=\mu+i\nu,
\ee
where the square root is continued from $\lambda_T=T(S+iB)$ at $\Omega_0=0$.
The corresponding dimensionless contour scales are
$\beta=\pi TB/2$, $\phi=\pi\mu/2$, and $\xi=\pi\nu/2$.

For the nearest pair,
\begin{equation}
D_{1,0}=\delta-\phi+i(\beta-\xi),
\quad
D_{2,0}=\delta+\phi+i(\beta+\xi).
\label{eq:CH_primitive_actions}
\end{equation}
The two lower-strip terms with the local signs give the pair probability
\begin{equation}
P_{\rm pair}^{\modelHC}
=
2e^{-2\beta}\left[\cosh(2\xi)+\cos(2\phi)\right],
\label{eq:HC_pair_probability}
\end{equation}
The dominant term sets the DDP exponential scale in the adiabatic regime $\beta-|\xi|\gg1$. The pair retains both primitive sectors and their interference.

The local factors are $\Gamma_{1,n}=\Gamma_{2,n}=-1$ and
$\Gamma_{3,n}=\Gamma_{4,n}=+1$.
Appendix~\ref{app:hc} derives the four families of contour
actions and sums the resulting series.
The origin of the two different hyperbolic denominators can
be seen without evaluating all the terms separately.
Remove the common phase and sign, and denote the first
pair of contributions by
\begin{equation}
\ell=2e^{-\beta}(\cos \phi\cosh \xi-i\sin \phi\sinh \xi),
\end{equation}

The pair in the upper half of the same $2\pi i$ cell has
the opposite local sign, conjugate phase factors, and
an additional suppression $r=e^{-2\beta}$.
Its contribution is therefore $-r\ell^*$.
Successive cells are suppressed by the common factor $r^2$.
The complete sum, apart from the common phase, is
\begin{equation}
\frac{\ell-r\ell^*}{1-r^2}
=\frac{\op{Re}\ell}{1+r}
+i\frac{\op{Im}\ell}{1-r}.
\label{eq:HC_quadrature_sum}
\end{equation}
The real and imaginary parts are thus subject to alternating
and nonalternating geometric sums, respectively. Their
different normalizations generate a $\cosh \beta$ and a
$\sinh \beta$ denominator.
Up to a common sign, the resummed contour amplitude is
\be
\mathcal A_{\rm ladd}^{\modelHC}
=e^{i\delta}\Bigg[
\frac{\cos\phi\cosh\xi}
{\cosh\beta}
-i\frac{\sin\phi\sinh\xi}
{\sinh\beta}
\Bigg],
\ee
and hence
\be
P_{\rm na}^{\modelHC}
=
\frac{\cos^2\phi\cosh^2\xi}
{\cosh^2\beta}
+
\frac{\sin^2\phi\sinh^2\xi}
{\sinh^2\beta}.
\label{eq:HC_ladder_probability}
\ee
This expression agrees with the exact Carroll-Hioe survival probability~\cite{HioeCarroll1985,HioeCarrollJOSAB1985,CarrollHioe1986}.

Because the asymptotic detunings are $-B$ and $+B$,
the diabatic transfer probability is
$P_d^{\modelHC}=1-P_{\rm na}^{\modelHC}$. It admits a
compact factorization:
\begin{equation}
P_d^{\modelHC}
=\frac{
[\cosh(2\beta)-\cosh(2\xi)]
[\cosh(2\beta)-\cos(2\phi)]
}{
\sinh^2(2\beta)
}.
\label{eq:HC_transfer_factorization}
\end{equation}
The first factor is governed by the unequal imaginary
actions of the two primitive contours, whereas the second
contains their relative real phase. Both factors are
nonnegative since $0\leq\xi\leq\beta$.

The Stokes curves in Fig.~\ref{fig:Hioe_Carroll} differ
qualitatively from those of the AE model in that they spiral
around the quasienergy poles. This follows directly from
the local phase integral. Indeed, the gap is
\begin{equation}
E_{\modelHC}^2(\tau)
=\frac{\Omega_0^2+(S+B\sinh\tau)^2}{\cosh^2\tau}.
\end{equation}
Near the pole $p_k=i\pi(k+1/2)$, its Laurent expansion
on the sheet specified in Appendix~\ref{app:hc} gives
\begin{equation}
TE_{\modelHC}(\tau)
=\frac{\nu-i(-1)^k\mu}{\tau-p_k}+O(1).
\end{equation}
On the opposite sheet the residue has the opposite sign,
which does not change the Stokes level-set geometry.
Writing $\tau-p_k=\rho e^{i\vartheta}$, the logarithmic
term of the phase integral gives the local Stokes condition
\begin{equation}
\nu\vartheta-(-1)^k\mu\ln\rho=\mathrm{const}.
\label{eq:HC_spirals}
\end{equation}
Thus the asymptotic Stokes curves are logarithmic spirals
around the poles, winding in opposite senses around successive
poles. For $S\ne0$, both $\mu$ and $\nu$ are nonzero and
$0<\nu<BT$. The change across $\Omega_0=B$ at fixed $S\ne0$ is smooth,
not a collision of singularities. The ratio $\mu/\nu$
controls the winding of the spirals; the two panels show
how their shape changes when $\Omega_0$ is varied through $B$.
In the AE limit $S\to0$, Eq.~\eqref{eq:HC_spirals} gives
locally circular level sets for $\Omega_0>B$ ($\nu\to0$)
and radial level sets for $\Omega_0<B$ ($\mu\to0$).

For fixed nonzero $S$ and $\Omega_0,B>0$, the parameters $BT$ and
$\nu$ are proportional to $T$, with $0<\nu<BT$.
The leading adiabatic term of Eq.~\eqref{eq:HC_ladder_probability}
is
\begin{equation}
P_{\rm na}^{\modelHC}\sim e^{-2(\beta-\xi)},
\qquad T\to\infty.
\label{eq:HC_adiabatic_asymptotic}
\end{equation}
At this order the two squared trigonometric factors add
to unity. An additional useful limit emerges when the coupling
is small compared with $\sqrt{B^2+S^2}$. Expanding the complex
pole scale about $\Omega_0=0$ gives
\begin{equation}
\lambda_T=T(S+iB)+\frac{T\Omega_0^2}{2(S+iB)}
+O\!\left(\frac{T\Omega_0^4}{|S+iB|^3}\right),
\end{equation}
and therefore
\begin{equation}
BT-\nu
=\frac{T\Omega_0^2B}{2(S^2+B^2)}
+O\!\left(\frac{T\Omega_0^4}{|S+iB|^3}\right).
\end{equation}
To leading order in this weak-coupling expansion, the
adiabatic exponent becomes
\begin{equation}
\pi(BT-\nu)\simeq
\frac{\pi T\Omega_0^2B}{2(B^2+S^2)}.
\label{eq:HC_LMSZ_exponent}
\end{equation}
This is precisely the LMSZ exponent of
Eq.~\eqref{eq:LMSZ-result} obtained by linearizing the
detuning around the real crossing
$\tau_0=-\arsinh(S/B)$: there
$\Omega(\tau_0)=\Omega_0B/\sqrt{B^2+S^2}$ and
$d\Delta/dt|_{\tau_0}=B/T$.
The linearized crossing therefore recovers the leading exponential rate of the exact CH probability.

For $S\to0$, Eq.~\eqref{eq:HC_ladder_probability} reduces to the Allen-Eberly result: $\nu=0$ for $\Omega_0>B$, while $\mu=0$ for $\Omega_0<B$. At $S=0$, $\Omega_0=B$, the transition points collide with a pole and the exact expression reaches the regular AE threshold limit. As $\Omega_0\to0$, one primitive suppression vanishes and the exact nonadiabatic probability tends to unity.

\section{The second Demkov-Kunike (DK2) model}
\label{sec:dk2}

The DK2 family has constant coupling and a hyperbolic-tangent detuning,
\begin{equation}
\Omega(\tau)=\Omega_0,
\quad
\Delta(\tau)=\Delta_0+B\tanh\tau,
\label{eq:dk2-model}
\end{equation}
with
\begin{equation}
E_2^2(\tau)=\Omega_0^2+\bigl(\Delta_0+B\tanh\tau\bigr)^2.
\label{eq:dk2-gap-squared}
\end{equation}
We take $T>0$, $\Omega_0>0$, and $B>0$. The sign of $\Delta_0$ is retained explicitly, although the transition probability is invariant under $\Delta_0\mapsto-\Delta_0$ together with interchange of the two asymptotic ends. The physical quasienergy branch is defined by $E_2(\tau)>0$ on the real axis and is then analytically continued to the relevant complex-time sheet. Since the coupling remains finite as $\tau\to\pm\infty$, we calculate the transition probability between the eigenstates of the two asymptotic Hamiltonians.

\subsection{Reduced DK2 model}
\label{sec:reduced_DK2}

\begin{figure}[tbph]
\centering
\includegraphics[width=0.40\columnwidth]{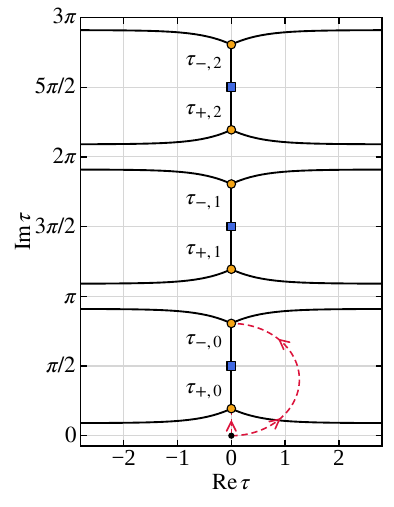}
\caption{Reduced-DK2 Stokes structure for $(\Omega_0,B)=(0.7,1.0)$. The orange circles mark the first three transition-point pairs and the blue squares the intervening poles. The black curves satisfy $\op{Im}[D(\tau)-D_{\pm,n}]=0$. The red dashed paths are phase-integration contours: the straight path reaches $\tau_{+,0}$, while the right-hand semicircle reaches $\tau_{-,0}$ without crossing the lower transition point or the first pole.}
\label{fig:reduced_DK2}
\end{figure}

The reduced (centered) DK2 model has $\Delta_0=0$,
\begin{equation}
\Omega(\tau)=\Omega_0,\quad
\Delta(\tau)=B\tanh\tau,
\label{eq:reduced_DK2_model}
\end{equation}
and we define
\begin{equation}
E_{\infty}=\sqrt{B^2+\Omega_0^2},
\quad
\vartheta=\arctan(\Omega_0/B).
\end{equation}
The dimensionless contour scales are
\begin{equation}
\beta=\frac{\pi TE_{\infty}}{2},\qquad
\xi=\frac{\pi TB}{2}.
\end{equation}
Figure~\ref{fig:reduced_DK2} displays the symmetric transition-point pairs, the intervening poles, and the pole bypass needed for the upper member of the nearest pair.

The two upper-half-plane transition-point families are
\bse
\begin{align}
\tau_{+,n}&=i(\vartheta+n\pi),
\label{eq:reduced_DK2_tau_plus}\\
\tau_{-,n}&=i(\pi-\vartheta+n\pi),
\quad n=0,1,\ldots .
\label{eq:reduced_DK2_tau_minus}
\end{align}
\ese
Their local factors are $\Gamma_{+,n}=-1$ and $\Gamma_{-,n}=+1$. Appendix~\ref{app:dk2reduced} gives the pole-bypass and endpoint-residue derivation of
\be
D_{+,n}=i[(2n+1)\beta-\xi],\quad
D_{-,n}=i[(2n+1)\beta+\xi].
\ee
The sum of the two terms in strip $n$ is
\begin{equation}
\mathcal A_n^{\rm red}
=
-2e^{-(2n+1)\beta}\sinh\xi.
\end{equation}
For $n=0$, the pair expression is
\begin{equation}
P_{\rm pair}^{\rm red}
=
4e^{-2\beta}\sinh^2\xi.
\end{equation}
The lower action gives the dominant exponential in the adiabatic regime $\beta-\xi\gg1$. Summing the nonalternating periodic contributions yields
\begin{equation}
\mathcal A_{\rm ladd}^{\rm red}
=
-\frac{\sinh\xi}{\sinh\beta},
\label{eq:reduced_DK2_ladder_amplitude}
\end{equation}
whose modulus squared agrees with the exact quasienergy-transition probability~\cite{DemkovKunike1969,SuominenGarraway1992}:
\begin{equation}
P_{\rm na}^{\rm red}
=
\frac{\sinh^2\xi}{\sinh^2\beta}
=\frac{\sinh^2(\pi TB/2)}{\sinh^2(\pi TE_{\infty}/2)}.
\label{eq:reduced_DK2_exact_probability}
\end{equation}
The purely imaginary actions do not produce trigonometric St\"uckelberg oscillations.

For $\Omega_0\to0$, a transition point reaches the real crossing and $P_{\rm na}^{\rm red}\to1$. For $B\to0$, the apparent pole is removable in the constant-gap limit and $P_{\rm na}^{\rm red}\to0$. The resummed expression gives both limits continuously.

\subsection{Full DK2 model}
\label{sec:full_DK2}

\begin{figure}[tbph]
\centering
\begin{tabular}{cc}
\includegraphics[width=0.40\columnwidth]{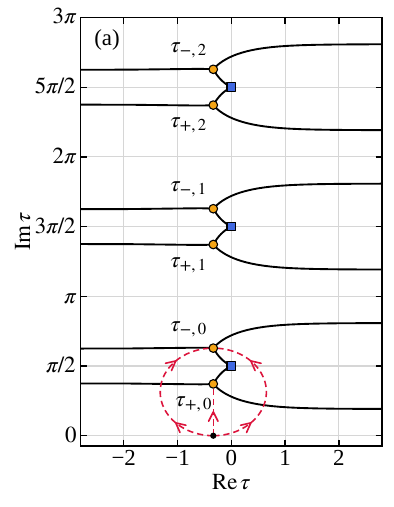} &
\includegraphics[width=0.40\columnwidth]{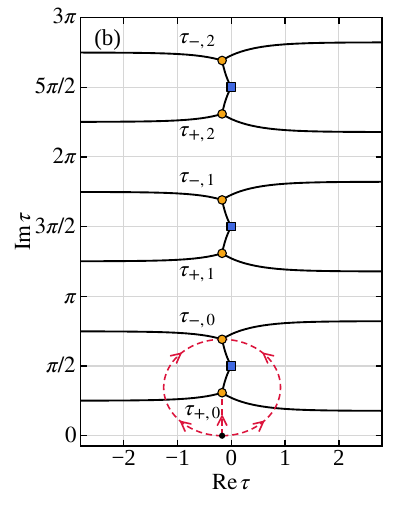} 
\end{tabular}
\caption{Full-DK2 Stokes structure for (a) no crossing, $(\Omega_0,B,\Delta_0)=(0.8,0.6,0.8)$, and (b) crossing, $(\Omega_0,B,\Delta_0)=(0.8,0.6,0.3)$. Orange circles and blue squares mark transition points and quasienergy poles. The black curves satisfy $\op{Im}[D(\tau)-D_{\pm,n}]=0$. The black dot marks the common real reference, the real projection of $\tau_{+,0}$. The vertical red dashed path reaches $\tau_{+,0}$; the left and right semicircular paths from the same reference reach $\tau_{-,0}$ and realize the distinct asymptotic periods.}
\label{fig:full_DK2}
\end{figure}

For nonzero offset $\Delta_0$,
\begin{equation}
\Omega(\tau)=\Omega_0,\quad
\Delta(\tau)=\Delta_0+B\tanh\tau,
\label{eq:full_DK2_model}
\end{equation}
with asymptotic gaps
\begin{equation}
E_-=\sqrt{\Omega_0^2+(\Delta_0-B)^2},
\quad
E_+=\sqrt{\Omega_0^2+(\Delta_0+B)^2}.
\end{equation}
The zero-parameter cases are obtained by continuity. 
Figure~\ref{fig:full_DK2} illustrates the Stokes geometry for both the crossing and the no-crossing regimes, and the two continuations of the action to the upper member of the lowest pair.

With the principal branch of $\artanh$, the two transition-point families in the upper half-plane are
\bse
\begin{align}
\tau_{+,0}&=\artanh[(-\Delta_0+i\Omega_0)/B],\\
\tau_{-,0}&=i\pi+\tau_{+,0}^*,\\
\tau_{\pm,n}&=\tau_{\pm,0}+in\pi,\qquad n=0,1,\ldots .
\end{align}
\ese
The contour calculation in Appendix~\ref{app:dk2full} gives the
imaginary action of the lower transition point, $D_c=D_{+,0}$, and the two
independent strip periods:
\bse
\begin{align}
\varkappa=\op{Im}D_c
&=\frac{\pi T}{4}(E_++E_--2B),\\
\Pi_+&=i\pi TE_+,\qquad \Pi_-=i\pi TE_-.
\end{align}
\ese
The action of the lowest point gives the one-point DDP probability
\begin{equation}
P_{\rm DDP}^{(1)}
=e^{-2\varkappa}
=\exp\!\left[-\frac{\pi T}{2}(E_++E_--2B)\right].
\label{eq:full_DK2_one_point_probability}
\end{equation}
The right and left continuations to the upper point give
$D_{-,0}^{\mathrm{R}}=D_c^*+\Pi_+$ and
$D_{-,0}^{\mathrm{L}}=D_c^*+\Pi_-$. It is convenient to define
the real contour scales $\beta_\pm=\Pi_\pm/(2i)=\pi TE_\pm/2$ and
\bse
\begin{align}
\xi_+&=\frac{D_{-,0}^{\mathrm{R}}-D_c}{2i}
=\beta_+-\varkappa=\frac{\pi T}{4}(2B+E_+-E_-),\\
\xi_-&=\frac{D_{-,0}^{\mathrm{L}}-D_c}{2i}
=\beta_--\varkappa=\frac{\pi T}{4}(2B-E_++E_-).
\end{align}
\ese
In particular, $\xi_+,\xi_->0$ for $\Omega_0,B>0$, since
$|E_+-E_-|<2B$. Thus the primitive pair on the right
has the action difference $2i\xi_+$ and that on the left has
the action difference $2i\xi_-$. The periodic increments
are $2i\beta_+$ and $2i\beta_-$, respectively.

The local DDP factors of the two transition points in each
strip are $-1$ and $+1$ and do not alternate upon translation
by $i\pi$. The corresponding geometric sums for the two continuations are
\bse
\begin{align}
\mathcal A_{\rm R}^{\rm DK2}
&=-e^{iD_c}(1-e^{-2\xi_+})\sum_{n=0}^{\infty}e^{-2n\beta_+}
=-e^{iD_c}\frac{1-e^{-2\xi_+}}{1-e^{-2\beta_+}},
\label{eq:full_DK2_right_ladder}\\
\mathcal A_{\rm L}^{\rm DK2}
&=-e^{iD_c}(1-e^{-2\xi_-})\sum_{n=0}^{\infty}e^{-2n\beta_-}
=-e^{iD_c}\frac{1-e^{-2\xi_-}}{1-e^{-2\beta_-}}.
\label{eq:full_DK2_left_ladder}
\end{align}
\ese

The two series correspond to alternative continuations of the same transition points.
For comparison, the known exact Gauss connection
coefficient~\cite{DemkovKunike1969,SuominenGarraway1992}
contains precisely the four contour scales $\beta_+,\beta_-,\xi_+,\xi_-$.
Up to a convention-dependent channel phase,
\begin{align}
C_{\rm exact}^{\rm DK2}
&=
e^{i\chi}\sqrt{\frac{\xi_+\xi_-}{\beta_+\beta_-}}
\frac{\Gamma(1+i\beta_+/\pi)\Gamma(1+i\beta_-/\pi)}
{\Gamma(1+i\xi_+/\pi)\Gamma(1+i\xi_-/\pi)}.
\label{eq:full_DK2_exact_coefficient}
\end{align}
Its modulus squared gives
\be
P_{\rm na}^{\rm DK2}
=
\frac{\sinh \xi_+\,\sinh \xi_-}
{\sinh \beta_+\,\sinh \beta_-}
=
\frac{\cosh(\pi TB)-\cosh[\pi T(E_+-E_-)/2]}
{2\sinh(\pi TE_+/2)\sinh(\pi TE_-/2)}.
\label{eq:full_DK2_exact_probability}
\ee

Using $\xi_++\xi_-=\pi TB$ and
$2\op{Im}D_c=\beta_++\beta_--\xi_+-\xi_-$, the known exact probability
in Eq.~\eqref{eq:full_DK2_exact_probability} can be
rewritten as
\begin{equation}
P_{\rm na}^{\rm DK2}
=P_{\rm DDP}^{(1)}
\frac{(1-e^{-2\xi_+})(1-e^{-2\xi_-})}
{(1-e^{-2\beta_+})(1-e^{-2\beta_-})}.
\label{eq:full-dk2-compact-factorization}
\end{equation}
Comparison with the two sums yields the exact identity
\begin{equation}
P_{\rm na}^{\rm DK2}
=\mathcal A_{\rm R}^{\rm DK2}
(\mathcal A_{\rm L}^{\rm DK2})^*
=\sqrt{P_{\rm R}^{\rm DK2}P_{\rm L}^{\rm DK2}},
\label{eq:full_DK2_geometric_mean}
\end{equation}
where $P_{\rm R,L}^{\rm DK2}=|\mathcal A_{\rm R,L}^{\rm DK2}|^2$.
The product is real and nonnegative because the sums
share the factor $e^{iD_c}$ and $\xi_+,\xi_-\ge0$. Equivalently,
\begin{align}
P_{\rm na}^{\rm DK2}
={}&P_{\rm DDP}^{(1)}(1-e^{-2\xi_+})(1-e^{-2\xi_-})
\sum_{m,n=0}^{\infty}e^{-2m\beta_+-2n\beta_-}.
\label{eq:full_DK2_double_sum}
\end{align}
The geometric-mean relation also provides analytic bounds on the exact
probability. Let
\begin{equation}
h_\varkappa(x)=\frac{1-e^{-2x}}{1-e^{-2(x+\varkappa)}}.
\end{equation}
Since $\beta_+=\xi_++\varkappa$ and $\beta_-=\xi_-+\varkappa$, the separately summed probabilities are
\be
P_{\rm L}^{\rm DK2}=P_{\rm DDP}^{(1)}h_\varkappa^2(\xi_-),
\quad
P_{\rm R}^{\rm DK2}=P_{\rm DDP}^{(1)}h_\varkappa^2(\xi_+).
\ee
For $\varkappa>0$ and $x\ge0$, $h_\varkappa(x)$ is monotonically increasing, with
$1-e^{-2x}\le h_\varkappa(x)\le1$. For $\Delta_0>0$, we have $\xi_+>\xi_-$, and hence
\begin{equation}
P_{\rm L}^{\rm DK2}\le P_{\rm na}^{\rm DK2}
\le P_{\rm R}^{\rm DK2}\le P_{\rm DDP}^{(1)}.
\label{eq:full_DK2_bracket}
\end{equation}
For $\Delta_0<0$ the right and left probabilities interchange. The two
contour sums therefore bracket the exact probability, and the
one-point DDP expression is an upper bound in both the crossing
and the no-crossing regimes.

The fractional discrepancy relative to the one-point result is
bounded by
\begin{equation}
0\le1-\frac{P_{\rm na}^{\rm DK2}}{P_{\rm DDP}^{(1)}}
\le e^{-2\xi_+}+e^{-2\xi_-}.
\label{eq:full_DK2_error_bound}
\end{equation}
Indeed, the ratio of exact to one-point probabilities is $h_\varkappa(\xi_+)h_\varkappa(\xi_-)$,
which is at most unity and at least $(1-e^{-2\xi_+})(1-e^{-2\xi_-})$.
Thus $\xi_+,\xi_-\gg1$ is a sufficient condition for small relative corrections.
A large lowest-point action $\varkappa$ alone is insufficient to ensure this:
in the no-crossing regime one of the two action differences may remain
small. At fixed nonzero $\Omega_0,B$ and fixed $\Delta_0$, all these action scales
grow linearly with $T$.

The nonuniformity of the one-point DDP approximation is
particularly pronounced in the no-crossing regime $\Delta_0>B$.
Consider the joint limit $T\to\infty$ and $\Omega_0\to0^+$, with
$B$, $\Delta_0$, and $T\Omega_0^2$ fixed. In this limit, $\varkappa$ and $\xi_+$
diverge, whereas $\xi_-$ remains finite. Equation
\eqref{eq:full-dk2-compact-factorization} then gives
\begin{equation}
\frac{P_{\rm na}^{\rm DK2}}{P_{\rm DDP}^{(1)}}
\longrightarrow
1-\exp\left[-\frac{\pi TB\Omega_0^2}{2(\Delta_0^2-B^2)}\right].
\label{eq:full_DK2_nonuniform}
\end{equation}
Thus, even for an arbitrarily large imaginary action of
the nearest transition point, the one-point DDP result
may substantially overestimate the exact probability.
The origin of this discrepancy is the cancellation between
the two primitive contour contributions on the left continuation:
their local signs are opposite, and the ratio of their magnitudes
does not vanish in the joint limit. For $\Delta_0<-B$, the same result
holds with the left and right continuations interchanged.

In the reduced-model limit $\Delta_0\to0$, $\beta_+=\beta_-$ and $\xi_+=\xi_-$;
the two bounds from the contour sums coincide with the exact result,
which reduces to the modulus squared of the reduced-DK2 ladder.
For fixed $B,T>0$, the limiting weak-coupling probability is
\begin{equation}
\lim_{\Omega_0\to0^+}P_{\rm na}^{\rm DK2}=
\begin{cases}
1,& |\Delta_0|<B,\\
\tfrac12,& |\Delta_0|=B,\\
0,& |\Delta_0|>B.
\end{cases}
\label{eq:full_DK2_weak_limit}
\end{equation}
The middle value is a limit toward a degenerate asymptotic gap,
not a scattering probability defined directly at the degeneracy.
The derivation is given in Appendix~\ref{app:dk2full}.
For $B\to0$ at fixed $\Omega_0>0$, the Hamiltonian becomes time independent
and the probability vanishes.

\section{Kato-Nakamura-Lakshmanan model}
\label{sec:knl}

The model of Kato, Nakamura, and Lakshmanan (KNL)~\cite{KatoNakamuraLakshmanan2003} has constant coupling and a detuning combining a hyperbolic secant and a hyperbolic tangent:
\be
\Omega(\tau)=\Omega_0,\quad
\Delta(\tau)=-B\tanh\tau-S\sech\tau,
\label{eq:knl-model}
\ee
We take $\Omega_0,B,S,T>0$; zero-parameter limits are taken by continuity. The gap is
\begin{equation}
E_{\rm KNL}(\tau)
=\sqrt{\Omega_0^2+\Delta^2(\tau)}.
\label{eq:knl-gap}
\end{equation}
The asymptotic Hamiltonians have eigenvalues $\pm\hbar E_{\infty}/2$, where
\begin{equation}
E_{\infty}=\sqrt{\Omega_0^2+B^2},\qquad
\phi=\frac{\pi TS}{2},\quad \xi=\frac{\pi TB}{2},\quad \beta=\frac{\pi TE_{\infty}}{2}.
\label{eq:knl-parameters}
\end{equation}
The probability $P_{\rm na}^{\rm KNL}$ is defined as the probability of evolving from the lower quasienergy eigenstate at $\tau=-\infty$ to the upper quasienergy eigenstate at $\tau=+\infty$. Since $\Omega_0$ remains finite at both endpoints, neither asymptotic eigenbasis is identified with the fixed diabatic basis.

\begin{figure}[tbph]
\centering
\includegraphics[width=0.40\columnwidth]{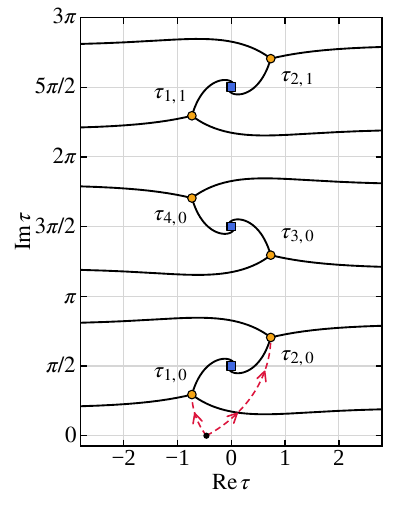}
\caption{Kato-Nakamura-Lakshmanan Stokes geometry for $(\Omega_0,B,S)=(1.6,1.2,1.6)$. Orange circles mark the four $2\pi i$-periodic transition-point families, and blue squares mark quasienergy poles. The black curves satisfy $\op{Im}[D(\tau)-D_{j,n}]=0$. The red dashed paths start from the common real reference $\tau_c=\arsinh(\op{Re}\sinh\zeta)$ and reach the first two transition points via their real projections; the second vertical leg bypasses $p_0$ on its right. The corresponding actions differ by the complex pole period $2\phi+2i\xi$.}
\label{fig:knl}
\end{figure}

The transition points satisfy
\begin{equation}
S+B\sinh\tau_k=\pm i\Omega_0\cosh\tau_k.
\end{equation}
With
\begin{equation}
\zeta=\arsinh\!\left[
\frac{-SB+i\Omega_0\sqrt{S^2+E_{\infty}^2}}{E_{\infty}^2}
\right],
\label{eq:knl-zeta}
\end{equation}
where $0<\op{Im}\zeta<\pi/2$ for the strictly positive parameters considered here, the four families are
\bse
\begin{align}
\tau_{1,n}&=\zeta+2\pi in,\\
\tau_{2,n}&=i\pi-\zeta+2\pi in,\\
\tau_{3,n}&=i\pi-\zeta^*+2\pi in,\\
\tau_{4,n}&=2\pi i+\zeta^*+2\pi in,
\end{align}
\label{eq:knl-families}
\ese
for $n=0,1,\ldots$. The family structure and the two intervening poles $p_0=i\pi/2$ and $p_1=3i\pi/2$ are shown in Fig.~\ref{fig:knl}.

Appendix~\ref{app:knl} derives the contour actions of KNL and Carroll-Hioe from the same quadratic quasienergy differential. Up to a common real reference phase $\delta$, they are
\bse
\begin{align}
D_{1,n}&=\delta-\phi+i(\beta-\xi+4n\beta),\\
D_{2,n}&=\delta+\phi+i(\beta+\xi+4n\beta),\\
D_{3,n}&=\delta+\phi+i(3\beta-\xi+4n\beta),\\
D_{4,n}&=\delta-\phi+i(3\beta+\xi+4n\beta).
\end{align}
\label{eq:knl-actions}
\ese
In the convention of Eq.~\eqref{eq:gamma-result}, the local factors are $\Gamma_{1,n}=\Gamma_{3,n}=+1$ and $\Gamma_{2,n}=\Gamma_{4,n}=-1$. The first turning point gives the dominant DDP scale,
\begin{equation}
P_{\rm DDP}^{(1),{\rm KNL}}
=e^{-2(\beta-\xi)},
\label{eq:knl-ddp-one}
\end{equation}
in the adiabatic regime $\beta-\xi\gg1$ at fixed $B>0$. The $S$ dependence thus disappears from the leading exponential, although it enters the relative phases. The two lower-strip terms with their local signs exhibit the interference explicitly:
\begin{equation}
P_{\rm pair}^{\rm KNL}
=2e^{-2\beta}\left[\cosh(2\xi)-\cos(2\phi)\right].
\label{eq:knl-pair}
\end{equation}
Its interference term is proportional to $e^{-2\beta}$. At fixed $B>0$ this term is exponentially smaller than the dominant contribution as $T\to\infty$. When $B=0$ the two primitive suppressions coincide and interference determines the leading probability.

Summing the four-family geometric series (Appendix~\ref{app:knl}) gives the resummed contour amplitude
\begin{equation}
\mathcal A_{\rm ladd}^{\rm KNL}
=e^{i\delta}\left[
\frac{\sinh \xi\cos \phi}{\sinh \beta}
-i\frac{\cosh \xi\sin \phi}{\cosh \beta}
\right],
\label{eq:knl-amplitude}
\end{equation}
and hence
\begin{equation}
P_{\rm na}^{\rm KNL}
=
\frac{\sinh^2 \xi\cos^2 \phi}{\sinh^2 \beta}
+
\frac{\cosh^2 \xi\sin^2 \phi}{\cosh^2 \beta}.
\label{eq:knl-exact}
\end{equation}
This probability is algebraically identical to Eq.~(64) of Ref.~\onlinecite{KatoNakamuraLakshmanan2003}, obtained there analytically. In the contour series, the cosine component retains its sign and the sine component alternates its sign under a half-cell shift, generating the two different hyperbolic denominators. This model combines the $\cosh \beta$ and $\sinh \beta$ normalizations within one solvable system.

For $B=0$, a constant rotation interchanges the diagonal and off-diagonal terms and gives the Rosen-Zener model, with $P_{\rm na}^{\rm KNL}=\sin^2 \phi\,\sech^2 \beta$. For $S=0$ the model reduces, up to a detuning sign, to reduced DK2, with $P_{\rm na}^{\rm KNL}=\sinh^2 \xi/\sinh^2 \beta$. Thus the contour representation connects the two models continuously.

\section{Discussion: periodic series and exact connection formulas}
\label{sec:discussion}

The contour calculations establish a common analytic structure for the exact transition probabilities of the models studied here. The principal results are summarized in Table~\ref{tab:exactness-status}. The exponential scale comes from the imaginary actions, the oscillatory factors from their real differences and local connection signs, and the hyperbolic denominators from periodic contour increments or connection normalization. These relations connect the DDP construction with superadiabatic and WKB theory~\cite{Joye1993,BerryLim1993,Olver1974,Dingle1973,Suzuki2024}, and the Lefschetz-thimble formulation~\cite{FukushimaShimazaki2020}.

The models fall into a small number of analytic families. LMSZ is the exceptional Weber case in which one active point already reproduces the exact probability. RZ, AE, and BB are special DK1 geometries; Carroll-Hioe enlarges the AE lattice from $i\pi$ to $2\pi i$ and requires four interlaced families. Reduced and full DK2 belong to a second hypergeometric family, with further solvable generalizations discussed in Ref.~\onlinecite{MargaryanGhazaryanIshkhanyan2025}. The Carroll-Hioe and Kato-Nakamura-Lakshmanan models share a common four-family residue structure, derived in Appendix~\ref{app:hc}. Their different local-factor parities interchange the $\cosh$ and $\sinh$ normalizations of the two quadrature components; the KNL limits recover the RZ and reduced DK2 expressions. The exact probabilities thus emerge from a small set of recurring analytic structures.

A particularly revealing comparison is RZ and AE: with identical quasienergy functions their actions and strip periods coincide, whereas their eigenvector rotations give opposite and equal local signs, respectively. Their $\sin^2 \phi$ and $\cos^2 \phi$ interference factors demonstrate that the quasienergy surface and eigenvector rotation provide complementary dynamical information.

Let $P_{\rm pair}$ be the modulus squared of the first paired terms in RZ, AE, or reduced DK2. In RZ and AE, $P_{\rm pair}=4e^{-2\beta}\sin^2 \phi$ and $4e^{-2\beta}\cos^2 \phi$, respectively, with the definitions of $\phi$ and $\beta$ in the corresponding sections. For reduced DK2, use $\xi=\pi TB/2$, $\beta=\pi TE_{\infty}/2$, so $P_{\rm pair}=4e^{-2\beta}\sinh^2\xi$. The exact probabilities then satisfy
\begin{equation}
P_{\rm na}=\frac{P_{\rm pair}}{(1-\eta e^{-2\beta})^2},\quad
\eta=\begin{cases}-1,&\text{RZ, AE},\\+1,&\text{reduced DK2}.\end{cases}
\label{eq:unified-pair-normalization}
\end{equation}
The two normalization classes follow from alternating versus nonalternating strip contributions.  For full DK1 above threshold, the distinct endpoint periods give the two normalization factors $(1+e^{-2\beta_-})^{-1}(1+e^{-2\beta_+})^{-1}$ in the exact alternating double probability series of Eq.~\eqref{eq:full_DK1_double_sum}. Below threshold the same factors multiply the scalar numerator of Eq.~\eqref{eq:full_DK1_subthreshold_prob}. CH and KNL combine the two classes within a single amplitude through the complementary parity of their real and imaginary components.

For full DK2, the two distinct asymptotic periods give the nonalternating denominator factors $1-e^{-2\beta_+}$ and $1-e^{-2\beta_-}$ in Eq.~\eqref{eq:full-dk2-compact-factorization}. The corresponding numerator factors $1-e^{-2\xi_+}$ and $1-e^{-2\xi_-}$ are determined by the two differences of contour actions, $D_{-,0}^{\mathrm{R}}-D_{+,0}=2i\xi_+$ and $D_{-,0}^{\mathrm{L}}-D_{+,0}=2i\xi_-$. Comparison with the known exact Gauss connection probability shows that the two alternative nonalternating contour sums give the geometric-mean relation in Eq.~\eqref{eq:full_DK2_geometric_mean}, equivalently the double series in Eq.~\eqref{eq:full_DK2_double_sum}.

The full DK2 factorization also quantifies the accuracy of the
one-point DDP approximation. The two alternative ladder
probabilities bracket the exact result, which is itself bounded
from above by the one-point DDP probability.
Equation~\eqref{eq:full_DK2_error_bound} gives a sufficient
accuracy criterion in terms of the two imaginary action
differences rather than the absolute size of the lowest action.
The nonuniform limit in Eq.~\eqref{eq:full_DK2_nonuniform}
provides an explicit example: in the weak-coupling no-crossing
regime the leading DDP exponential is accompanied by a finite,
potentially small factor originating from cancellation between
oppositely signed contour contributions. Thus, in addition to
the leading exponential suppression, the relative sizes and
signs of the contributing terms are essential for assessing
the accuracy of DDP.

The hyperbolic factors produced by the contour periods are also characteristic of gamma-function connection coefficients:
\be\label{eq:gamma-modulus-identities}
|\Gamma(ix)|^2 = \frac{\pi}{x\sinh(\pi x)},\quad \left|\Gamma\!\left(\tfrac12+ix\right)\right|^2
=\frac{\pi}{\cosh(\pi x)}.
\ee
Differences between the real parts of paired phase integrals account for trigonometric interference.

For the two full DK models, the gamma-function connection coefficients in Appendices~\ref{app:dk1full} and~\ref{app:dk2full} provide a complementary representation of the contour factors. In DK1 the two endpoint gaps determine the hyperbolic scales and the pole period determines the oscillatory factor, which continues to a hyperbolic cosine below threshold. In DK2 the same connection scales appear directly as the two endpoint periods and the two imaginary-action differences.

In the solvable models considered here, the phase differential reduces, after a suitable change of variable, to a rational function times the square root of a quadratic polynomial. The resulting genus-zero curve explains why its periods can be expressed in terms of a small number of residues and asymptotic gaps.  

\begin{table}[tbph]
\caption{Complex-time structures and the exact probability relations obtained in the model calculations.}
\label{tab:exactness-status}
\centering
\begin{tabular}{@{}p{0.16\textwidth}p{0.31\textwidth}p{0.43\textwidth}@{}}
\hline
\tcell{Model} & \tcell{Contour structure} & \tcell{Result} \\
\hline
\tcell{LMSZ} & \tcell{Single active simple point.} & \tcell{One-point DDP gives the exact probability.} \\
\tcell{Rosen-Zener} & \tcell{$i\pi$-periodic pairs, opposite local factors.} & \tcell{Sine interference and alternating geometric sum reproduce the exact probability.} \\
\tcell{Allen-Eberly} & \tcell{Same gap and periods as RZ; equal local factors.} & \tcell{Cosine interference and alternating geometric sum reproduce the exact probability; the subthreshold pair gives a hyperbolic cosine.} \\
\tcell{Bambini-Berman} & \tcell{Degenerate initial endpoint, two pole bypasses.} & \tcell{Contour series reproduces the real endpoint coherence by comparison with the exact result; endpoint projection gives the diabatic probability.} \\
\tcell{Full DK1} & \tcell{Common pole, unequal endpoint gaps; real or imaginary pole period.} & \tcell{Exact alternating double geometric probability series with two endpoint normalizations.} \\
\tcell{Carroll-Hioe} & \tcell{Four $2\pi i$-periodic families.} & \tcell{Four-family sum reproduces the exact probability with complementary hyperbolic denominators.} \\
\tcell{Reduced DK2} & \tcell{Two periodic families, imaginary actions.} & \tcell{Nonalternating geometric sum reproduces the exact probability.} \\
\tcell{Full DK2} & \tcell{Two endpoint periods and two upper-point continuations.} & \tcell{The two alternative ladder probabilities bracket the exact value; their geometric mean equals it.} \\
\tcell{Kato-Nakamura-Lakshmanan} & \tcell{Four periodic families, alternating real pole increments.} & \tcell{Four-family sum reproduces the exact probability with the CH denominators interchanged.} \\
\hline
\end{tabular}
\end{table}

\section{Conclusions}

We have developed a unified complex-time analysis of exactly solvable two-state quantum models using the Dykhne-Davis-Pechukas construction. The normalized local connection factors give the signs of the transition-point contributions, and the residues of the quasienergy differential together with the asymptotic gaps determine the phase integrals and periodic increments analytically.

The LMSZ probability follows exactly from a single transition point. For RZ and AE, identical quasienergy surfaces generate sine and cosine interference through different local factors. The periodic contour series reproduce the exact RZ, AE, Carroll-Hioe, reduced DK2, and Kato-Nakamura-Lakshmanan probabilities. In BB, the series reproduces the real endpoint coherence, and the endpoint projection gives the diabatic probability.  For full DK1, the unequal endpoint periods govern an exact alternating double geometric probability series, with a scalar continuation below $\Omega_0=B$. For full DK2, the geometric mean of the probabilities from the two alternative DDP ladder sums equals the known exact result, with a nonalternating double geometric representation. 

For full DK2, we also obtain analytic bounds on the
exact probability and on the error of the one-point DDP approximation.
The joint weak-coupling and adiabatic limit in the no-crossing regime
demonstrates that a large imaginary action need not ensure relative
accuracy: an action difference can remain finite, and cancellation
between the two corresponding contour contributions then modifies
the leading DDP probability by a finite factor.

The common mathematical structure underlying these results is the reduced genus-zero quasienergy curve, whose periods are determined by residues and asymptotic gaps. The contour geometry fixes the exponential suppression, the local factors determine the interference, and the periodic terms or endpoint factors provide the normalizations. These relations provide a basis for constructing and testing improved DDP approximations for models without known exact solutions.

\acknowledgments
This research is supported by the QuantERA project QUARCKS and the Horizon Europe Staff Exchange project EQSTASE.

\appendix

\section{Local simple-turning-point connection and the factor \texorpdfstring{$\Gamma_k$}{Gamma-k}}
\label{app:general-proof}

The first Volterra iteration, Eq.~\eqref{eq:first-volterra}, and the
normalized local connection, Eq.~\eqref{eq:local-cycle-contribution},
have the same leading exponential but different prefactors. To see the
distinction, write the first-iteration integrand as
\begin{equation}
g(\tau)e^{i\mathcal D(\tau)}
=\exp[i\mathcal D(\tau)+\log g(\tau)].
\end{equation}
Its prefactor-weighted critical points satisfy
\begin{equation}
iT\mathcal E(\tau)+\frac{g'(\tau)}{g(\tau)}=0.
\end{equation}
Set $z=\tau-\tau_k$, $q_k=\sqrt{f'_k}$ and
$r_k=\op{Res}_{\tau=\tau_k}g(\tau)$. At a simple turning point,
Eq.~\eqref{eq:gamma-result} and the local phase expansion give
\bse
\begin{align}
\mathcal E(\tau)&=q_kz^{1/2}[1+O(z)],&
g(\tau)&=\frac{r_k}{z}+O(1),\\
\mathcal D(\tau)-\mathcal D_k
&=\frac{2Tq_k}{3}z^{3/2}[1+O(z)].
\end{align}
\ese
Consequently, a nearby critical point of the prefactor-weighted
integrand satisfies
\begin{equation}
z_s^{3/2}=\frac{1}{iTq_k}+O(T^{-5/3}),\qquad
z_s=O(T^{-2/3}).
\end{equation}
The prefactor-weighted critical points thus approach the WKB/DDP turning points on the scale $T^{-2/3}$.

In the local phase coordinate $w=(2Tq_k/3)z^{3/2}$ the leading
differential is $g(\tau)d\tau=(2r_k/3)dw/w$.
The conventional first-iteration turning-point detour winds once in the local phase variable $w$, with closure in the decaying sectors and the orientation of Eq.~\eqref{eq:gamma-result}. Its residue gives the Davis-Pechukas coefficient~\cite{DavisPechukas1976},
\begin{equation}
\Delta a_+^{(k,1)}
\sim\frac{2r_k}{3}e^{i\mathcal D_k}\oint\frac{e^{iw}}{w}\,dw
=\frac{4\pi i r_k}{3}e^{i\mathcal D_k}
=\frac{\pi}{3}\Gamma_k e^{i\mathcal D_k},
\qquad \Gamma_k=4ir_k .
\label{eq:app-volterra-prefactor}
\end{equation}
The higher Volterra iterations contribute at the same exponential order and restore the unit magnitude of the local connection multiplier.

The normalized connection matches both adiabatic amplitudes through the turning-point region. The local Langer
coordinate may be taken as
\begin{equation}
\zeta_k=\left[\frac{3}{2T}
(\mathcal D(\tau)-\mathcal D_k)\right]^{2/3}.
\end{equation}
The two-component matching of Davis and Pechukas (their Sec.~V), equivalently the WKB connection formulation~\cite{DavisPechukas1976,Suzuki2024}, gives
\begin{equation}
\Delta a_+^{(k)}\sim\Gamma_k e^{i\mathcal D_k}a_- .
\end{equation}
The connection supplies the unit magnitude of $\Gamma_k$, the derivative-coupling residue supplies its sign, and the oriented intersection number $n_k$ supplies its weight in Eq.~\eqref{eq:general-multipoint-amplitude}.
Under channel rephasing, the local factors and adiabatic amplitudes transform together with the diagonal Berry connections.

\section{Contour invariants and periodic series}
\label{app:contours}

\subsection{Contour classes, indentations, and strip periods}

The relative-homology construction in
Sec.~\ref{sec:contours-poles} uses the physical contour
$C_{\mathbb R}$ lifted from $\mathcal E(\tau)>0$ on the real axis.
The leading turning-point decomposition may require additional
endpoint and pole classes:
\begin{equation}
[C_{\mathbb R}]_{\rm DDP}=
\sum_k n_k[J_k]+\sum_\alpha m_\alpha[J^{\rm end}_\alpha]
+\sum_p\ell_p[\gamma_p].
\end{equation}
Here $J^{\rm end}_\alpha$ denotes an endpoint-supported class and $\gamma_p$ a pole cycle.

For an ordinary pole of the first-iteration integrand
$j(\tau)=g(\tau)e^{i\mathcal D(\tau)}$, the full winding is given
by Eq.~\eqref{eq:g-pole}. For a left-to-right contour with a pole on
its path, upper and lower indentations yield
\bse
\begin{align}
\int_{C_{\rm upper}}j(\tau)d\tau
&=\op{PV}\int j(\tau)d\tau-i\pi\op{Res}_{\tau=p}j(\tau),\\
\int_{C_{\rm lower}}j(\tau)d\tau
&=\op{PV}\int j(\tau)d\tau+i\pi\op{Res}_{\tau=p}j(\tau).
\end{align}
\ese
The signs reverse with contour orientation. The indentation, not
the principal value, supplies the half-residue.

For a simple quasienergy pole, write
$\mathcal E(\tau)=r_p/(\tau-p)+e_0+O(\tau-p)$ on the
chosen sheet. Integration gives
\begin{equation}
\mathcal D(\tau)=\mathcal D_*+Tr_p\log(\tau-p)
+Te_0(\tau-p)+O((\tau-p)^2).
\end{equation}
In polar coordinates $\tau-p=\rho e^{i\vartheta}$ this implies
\begin{align}
\op{Im}\mathcal D(\tau)
&=\op{Im}\mathcal D_*+
T\op{Re}(r_p)\vartheta+T\op{Im}(r_p)\ln\rho
+T\op{Im}(e_0\rho e^{i\vartheta})+\cdots .
\end{align}
Thus the leading local constant-$\op{Im}\mathcal D$ curves are
radial for real $r_p$ and circular for imaginary $r_p$.
For a genuinely complex residue, $\op{Re}(r_p)\op{Im}(r_p)\ne0$, the leading local curves are logarithmic spirals,
\begin{equation}
\rho(\vartheta)=\rho_0
\exp\left[-\frac{\op{Re}(r_p)}{\op{Im}(r_p)}
(\vartheta-\vartheta_0)\right].
\label{eq:common-pole-spiral}
\end{equation}
The sign of the ratio of residue components determines the sense of winding, independently of the overall sheet sign.
The regular part determines the corrections to these local curves;
whether they connect to a given turning-point sector must be
established by global continuation.
The full and half-cycle shifts are those of
Eq.~\eqref{eq:half-residue}, with the residue evaluated on the lifted
sheet.

For a periodic lifted contour family with imaginary translation
$ih$, suppose that a contour and its translation by $ih$ can be joined
through an asymptotic end on their specified sheets without
additional windings, and that $\mathcal E(\tau)\to E_{\rm end}$
there. The horizontal parts cancel under translation, and the
vertical closing segment gives the common strip rule
\begin{equation}
D_{n+1}-D_n=ihT E_{\rm end}.
\label{eq:common-strip-period}
\end{equation}
Families closing through different ends acquire the periods of their respective endpoint gaps, supplemented by the residues of any enclosed poles.

\subsection{Geometric sums}

With the strip-period rule in Eq.~\eqref{eq:common-strip-period},
a translation by $ih$ multiplies the exponential factor by
$e^{-hTE_{\rm end}}$. For a preserved signed contour weight,
or for a weight alternating with successive translations,
the ratio is respectively $+e^{-hTE_{\rm end}}$ or
$-e^{-hTE_{\rm end}}$. Setting $2\beta=hTE_{\rm end}$ gives the
geometric identities in Sec.~\ref{sec:periodic-resummation}.
The assumption $\beta>0$ ensures absolute convergence.

For four interlaced families with a common cell multiplier
$r^2$, the numerator $\ell_0+\eta r\ell_0^*$ equals
$(1+\eta r)\op{Re}\ell_0+i(1-\eta r)\op{Im}\ell_0$.
Dividing by $1-r^2=(1-\eta r)(1+\eta r)$ gives
Eq.~\eqref{eq:common-four-family-sum}. 
For unequal endpoint periods, the corresponding ratios must
be kept distinct, as in Appendices~\ref{app:dk1full}
and~\ref{app:dk2full}.

\section{Common contour derivation for Rosen-Zener and Allen-Eberly}
\label{app:rz}
\label{app:ae}

\subsection{Quasienergy and contour actions}

Above the AE coalescence threshold, both models have the same
quasienergy function
\begin{equation}
E(\tau)=\sqrt{u^2+v^2\sech^2\tau},
\qquad u,v>0,
\label{eq:rz-ae-common-gap}
\end{equation}
with $(u,v)=(\Delta_0,\Omega_0)$ for RZ and
$(u,v)=(B,\sqrt{\Omega_0^2-B^2})$ for AE. Its physical branch is
positive on real time. The roots are
\begin{equation}
\tau_k^\pm=\pm\arsinh(v/u)+i\pi(k+1/2),
\end{equation}
while the intervening poles are $p_k=i\pi(k+1/2)$.
This recovers Eqs.~\eqref{eq:RZ_transition_points}
and~\eqref{eq:AE_transition_points}, since
$\arsinh(\sqrt{\Omega_0^2-B^2}/B)=\arcosh(\Omega_0/B)$.

The reference point may be chosen at $\tau=0$.
For the right-hand contour in the first strip, extend the real
segment to a large positive real time, rise vertically by
$i\pi/2$, and return horizontally to $\tau_0^+$.
The quasienergy is real on the two horizontal portions;
in the asymptotic region it tends to $u$. Reflection gives the
analogous left contour, with the opposite real phase and the
same imaginary part. Thus
\begin{equation}
\op{Im}D_0^+=\op{Im}D_0^-=\frac{\pi Tu}{2}.
\end{equation}
Near $p_0=i\pi/2$, the continuation from the right gives
$E(\tau)=-iv/(\tau-p_0)+O(\tau-p_0)$.
The opposite bypasses to the reflection-related turning points
give one relative semicircular period on the lifted surface:
\begin{equation}
D_0^+-D_0^-=i\pi T\op{Res}_{\tau=p_0}E
=\pi Tv .
\end{equation}

The residue calculation can also be checked by the common map
$y=\sinh\tau$. The two nearest points project to
$y=i\sqrt{1+(v/u)^2}$, and the phase differential becomes
\begin{equation}
TE(\tau)d\tau
=T\frac{\sqrt{u^2(1+y^2)+v^2}}{1+y^2}\,dy.
\end{equation}
The pole at $y=i$ has residue $-iTv/2$. The two opposite
indentations give $\pm\pi Tv/2$, while the segment on the
imaginary $y$ axis gives a purely imaginary principal value.
Its value is fixed by the asymptotic vertical segment derived
above. This explicitly relates the half-residue to the two
inverse branches of $\tau=\arsinh y$ without evaluating a
phase integral by quadrature.

Since $E^2(\tau)$ is $i\pi$ periodic and the asymptotic
gap is $u$ at both ends, Eq.~\eqref{eq:common-strip-period}
gives $D_{k+1}^\pm-D_k^\pm=i\pi Tu$. Therefore
\begin{equation}
D_k^\pm=\pm\frac{\pi Tv}{2}
+i(2k+1)\frac{\pi Tu}{2},
\label{eq:rz-ae-common-actions}
\end{equation}
which yields Eqs.~\eqref{eq:RZ_Dk} and
\eqref{eq:AE_Dk}.

To determine the nearest-pair intersection numbers, write $\tau=x+iy$ and $\phi=\op{Re}D$, $\varkappa=\op{Im}D$. In the open half-strip $x>0$, $0<y<\pi/2$, the imaginary part of $E^2$ is negative. The continuation of the physical gap has $\op{Re}E>0$ and $\op{Im}E<0$, so $\partial_x\phi=T\op{Re}E>0$ and $\partial_y\phi=-T\op{Im}E>0$. On $x=0$, $\phi=0$, and $\phi\to+\infty$ as $x\to+\infty$. The equation $\phi=\pi Tv/2$ therefore defines a unique curve $x(y)$ for each $0\le y<\pi/2$. On the upper boundary the gap is imaginary between the pole and the right turning point, so $\phi$ is constant there and equal to $\pi Tv/2$; beyond the turning point it increases strictly. Monotonicity in $y$ then gives $x(y)\to\arsinh(v/u)$ as $y\to\pi/2$.

Along this dual cycle, $d\varkappa/dy=T|E|^2/\op{Re}E>0$. At the real axis $dx/dy=\op{Im}E/\op{Re}E=0$, so the crossing is transverse and vertical. This defines the dual cycle linking the right turning point to the physical real axis within the first strip. Reflection $\tau\mapsto-\tau^*$ gives the left cycle with a transverse crossing of the same orientation. Orienting both dual cycles upward therefore gives $n_0^+=n_0^-=1$ in Eq.~\eqref{eq:nk}; the RZ and AE local signs then determine the relative interference.

\subsection{Different local factors on the same quasienergy surface}

Although the quasienergy is identical under the above parameter
correspondence, the eigenvector rotation and its derivative
coupling are different:
\bse
\begin{align}
g_{\rm RZ}(\tau)&=-\frac{\Delta_0\Omega_0\sech\tau\tanh\tau}
{2E_{\rm RZ}^2(\tau)},\\
g_{\rm AE}(\tau)&=-\frac{B\Omega_0\sech\tau}
{2E_{\rm AE}^2(\tau)} .
\end{align}
\ese
In either model, $g(\tau+i\pi)=-g(\tau)$, because the
sech factor reverses sign. From
$\Delta(\tau_k)=\sigma_k i\Omega(\tau_k)$ and
Eq.~\eqref{eq:gamma-result}, the first RZ pair has opposite
local factors and the first AE pair has equal factors:
\bse
\begin{align}
\text{RZ:}\quad\Gamma_k^+&=-\Gamma_k^-=(-1)^{k+1},\\
\text{AE:}\quad\Gamma_k^+&=\Gamma_k^-=(-1)^{k+1}.
\end{align}
\ese
With $\phi=\pi Tv/2$ and $\beta=\pi Tu/2$, the two primitive terms
are respectively
\bse
\begin{align}
\ell_{\rm RZ}&=-2ie^{-\beta}\sin \phi,\\
\ell_{\rm AE}&=-2e^{-\beta}\cos \phi.
\end{align}
\ese
Both series have the ratio $-e^{-2\beta}$.
Applying Eq.~\eqref{eq:common-ladder-sum} gives
Eqs.~\eqref{eq:RZ_A_ladder} and~\eqref{eq:AE_A_ladder}.
The sine versus cosine interference is therefore a consequence
of the different local rotation signs, not of different
quasienergy periods.

For AE below threshold, $0<\Omega_0<B$, the two nearest points are given in Sec.~\ref{sec:ae}. With $q_0=\sqrt{B^2-\Omega_0^2}$ and $\vartheta=\arcsin(\Omega_0/B)$, the lower point is reached along the straight imaginary segment. Set $h=\sin\vartheta=\Omega_0/B$ and $\sin y=h\sin\varphi$. Then
\begin{equation}
D_1=iTB h^2\int_0^{\pi/2}\frac{\cos^2\varphi}{1-h^2\sin^2\varphi}\,d\varphi
=\frac{i\pi T}{2}(B-q_0).
\end{equation}
For the upper point, use a contour closing through $\op{Re}\tau\to+\infty$ to the translated real reference point $i\pi$, followed by downward continuation to $i(\pi-\vartheta)$. Equation~\eqref{eq:common-strip-period} gives the action $i\pi TB$ to the translated reference, and the final vertical segment subtracts $D_1$. Thus
\begin{equation}
D_2=i\pi TB-D_1=\frac{i\pi T}{2}(B+q_0).
\end{equation}
Both roots have $\Delta/\Omega=i$, so their local factors are $-1$. Translation by $i\pi$ adds $i\pi TB$ to each action and reverses the local factor. The resulting geometric series is
\begin{equation*}
-\frac{\cosh(\pi Tq_0/2)}{\cosh(\pi TB/2)},
\end{equation*}
reproducing the subthreshold AE probability. The two imaginary actions furnish a direct contour interpretation of the hyperbolic cosine. As $\Omega_0\to B$, the modulus squared of the summed amplitude approaches the constant-gap probability in Eq.~\eqref{eq:AE_threshold}.

\section{Bambini-Berman: endpoint projection and pole bypasses}
\label{app:bb}

The gap of the $\Delta_0=B$ model can be written as
\begin{equation}
E_{\rm BB}(\tau)
=\sech\tau\sqrt{\Omega_0^2+B^2e^{2\tau}} .
\end{equation}
At $\tau\to-\infty$ it behaves as
$2\Omega_0e^\tau+O(e^{3\tau})$, and
$\Omega(\tau)/\Delta(\tau)=(\Omega_0/B)e^{-\tau}\to\infty$.
The regularized initial endpoint defines the equal-superposition basis of Sec.~\ref{sec:bb}, with $D(-\infty)=0$; the final basis has $|\nu_+\rangle=|2\rangle$. The initial projection supplies the two amplitudes with equal weight.
For an initial state $|1\rangle$ the endpoint projection and
unitarity of $\mathcal S_{\rm ad}$ give
\begin{equation}
P_d^{\rm BB}=\frac12|\mathcal S_{++}+\mathcal S_{+-}|^2
=\frac12[1+2\op{Re}(\mathcal S_{++}\mathcal S_{+-}^*)].
\end{equation}
Thus the contour comparison here concerns the real part of
$C_{\rm BB}$ in Eq.~\eqref{eq:bb-endpoint-coherence}.

The analytically continued coupling is
\begin{equation}
g_{\rm BB}(\tau)=
-\frac{B\Omega_0\sech\tau(1+\tanh\tau)}
{2E_{\rm BB}^2(\tau)} .
\end{equation}
The roots and poles in the first strip are
$\tau_{c,0}=\ln(\Omega_0/B)+i\pi/2$ and $p_0=i\pi/2$,
and repeat under translations by $i\pi k$.
Equation~\eqref{eq:gamma-result} gives
\begin{equation}
\op{Res}_{\tau=\tau_{c,k}}g_{\rm BB}
=\frac{i(-1)^k}{4},\qquad
\Gamma_k=(-1)^{k+1}.
\end{equation}
The two paths within a strip reach the same turning point;
they differ by their bypasses of the quasienergy pole, not by
their local factors.

For $\Omega_0>B$, put $q=\sqrt{\Omega_0^2-B^2}$ and
$\epsilon=\tau-p_0$. The local gap obeys
\begin{equation}
E_{\rm BB}^2(p_0+\epsilon)
=-\frac{q^2}{\epsilon^2}+\frac{2B^2}{\epsilon}+O(1).
\end{equation}
Its residues on the two sheets are $\pm iq$.
The complete relative pole cycle gives
$D_{0,+}-D_{0,-}=2\pi Tq$.

The average of the two actions is particularly transparent in the
endpoint coordinate $x=e^\tau$ already introduced in
Eq.~\eqref{eq:bb-x-data}. The endpoint is $x=0$ and the
first root is $x=i\Omega_0/B$. On $x=iu$ the principal value contribution
is purely imaginary:
\begin{equation}
\frac{D_{0,+}+D_{0,-}}{2}
=2iT\op{PV}\int_0^{\Omega_0/B}
\frac{\sqrt{\Omega_0^2-B^2u^2}}{1-u^2}\,du=i\pi TB .
\label{eq:bb-pv-common}
\end{equation}
Put $u=(\Omega_0/B)\sin\theta$ and $h=\Omega_0/B>1$. The real integral reduces to
\begin{equation}
\frac{\Omega_0^2}{B}\left[
\frac{\pi}{2h^2}+
\left(1-\frac1{h^2}\right)
\op{PV}\int_0^{\pi/2}\frac{d\theta}{1-h^2\sin^2\theta}
\right].
\end{equation}
The last principal value vanishes: $z=\tan\theta$ gives
$\op{PV}\int_0^\infty dz/[1-(h^2-1)z^2]=0$.
This establishes Eq.~\eqref{eq:bb-pv-common}. The opposite indentations around
$x=i$ give $\pm\pi Tq$ from its quasienergy-differential residue
$-iTq$.

In the right asymptotic region $E_{\rm BB}\to2B$,
so the $i\pi$ strip increment is $2\pi iTB$ by
Eq.~\eqref{eq:common-strip-period}. It follows that
\begin{equation}
D_{k,\pm}=\pm\pi Tq+i(2k+1)\pi TB.
\end{equation}
The primitive coherence term is
$-2e^{-\beta}\cos\phi$, for $\beta=\pi TB$ and $\phi=\pi Tq$;
the series ratio is again $-e^{-2\beta}$. The common sum
\eqref{eq:common-ladder-sum} reproduces
Eq.~\eqref{eq:bb-coherence-sum}, with both contour scales
twice those of the corresponding AE calculation.

For $\Omega_0<B$, put $q_0=\sqrt{B^2-\Omega_0^2}$ and $h=\Omega_0/B<1$.
The turning point $x=ih$ now lies below the pole $x=i$ on
the imaginary axis. The direct contour in
Fig.~\ref{fig:bb-stokes}(b) reaches this root without a pole
indentation. Its action is
\begin{align}
D_{0,-}
&=2iT\int_0^h\frac{\sqrt{\Omega_0^2-B^2u^2}}{1-u^2}\,du
\nonumber\\
&=2iT\frac{\Omega_0^2}{B}\left[
\frac{\pi}{2h^2}+
\left(1-\frac1{h^2}\right)
\frac{\pi}{2\sqrt{1-h^2}}\right]
\nonumber\\
&=i\pi T(B-q_0).
\end{align}
Here the substitution $u=h\sin\theta$ gives the same
integral as in the superthreshold calculation, but now
$\int_0^{\pi/2}d\theta/(1-h^2\sin^2\theta)
=\pi/(2\sqrt{1-h^2})$ without a principal value.

The other red path in Fig.~\ref{fig:bb-stokes}(b)
approaches the root from above after bypassing the pole on
the right. Together with the reversed direct path, it gives
a counterclockwise relative cycle about the pole on the
lifted sheet, on which $\sqrt{\Omega_0^2+B^2x^2}=iq_0$ at $x=i$
by continuation from the right. Consequently,
\begin{align}
\op{Res}_{x=i}\left(2T\frac{\sqrt{\Omega_0^2+B^2x^2}}{1+x^2}\,dx\right)
&=Tq_0,\\
D_{0,+}-D_{0,-}&=2\pi iTq_0,\\
D_{0,+}&=i\pi T(B+q_0).
\end{align}
These are the two actions of Eq.~\eqref{eq:bb-subthreshold-actions},
obtained from the subthreshold contours.
Both contours end at the same transition point and have the
same local factor. The strip period remains $2\pi iTB$, so
the paired contour sum becomes
\begin{equation}
\sum_{k=0}^\infty C_k
=-2e^{-\beta}\cosh(\pi Tq_0)
\sum_{k=0}^\infty(-e^{-2\beta})^k
=-\frac{\cosh(\pi Tq_0)}{\cosh \beta}.
\end{equation}
The endpoint projection then gives
Eq.~\eqref{eq:bb-subthreshold-probability}.
At $\Omega_0=B$ the root collides with $p_0$ and the ordinary
simple-turning-point construction is singular; the scalar
probability is obtained as the continuous limit.

\section{Full DK1: unequal asymptotic gaps and the common pole}
\label{app:dk1full}

\subsection{Contour actions above threshold}

Assume $\Omega_0,B,\Delta_0>0$, $\Delta_0\ne B$ and first $\Omega_0>B$. The two roots
of the quadratic equation in $\tanh\tau$ given in
Sec.~\ref{sec:dk1full} determine the left and right sectors
$\tau_L$ and $\tau_R$ in the first strip. Put
$q=\sqrt{\Omega_0^2-B^2}$ and $\epsilon=\tau-p$, where
$p=i\pi(n+1/2)$. The local expansions are
\bse
\begin{align}
E_1^2(\tau)&=-\frac{q^2}{\epsilon^2}
+\frac{2\Delta_0B}{\epsilon}+O(1),\\
E_1(\tau)&=\frac{iq}{\epsilon}
-\frac{i\Delta_0B}{q}+O(\epsilon),\\
D(\tau)&=D_*+iTq\log\epsilon
-\frac{iT\Delta_0B}{q}\epsilon+O(\epsilon^2).
\end{align}
\ese
The logarithm supplies the pole period, and the
linear term bends the local Stokes curves.
The two turning-point sectors have distinct Stokes levels;
the common pole governs the relative contour cycle between
them [Fig.~\ref{fig:full_DK1}(a)].

On the physical sheet the asymptotic gaps are
$E_-=|\Delta_0-B|$ and $E_+=\Delta_0+B$. Join each upper contour to the
reverse of its conjugate lower continuation, all referenced
to the same real phase. The left-sector cycle closes through
the left asymptotic region, whereas the right-sector cycle
closes through the right region; the oriented vertical
displacement in each phase integral is $i\pi$. Consequently,
\begin{align}
D_L^{\rm up}-D_L^{\rm low}
&=i\pi T|\Delta_0-B|,&
D_R^{\rm up}-D_R^{\rm low}
&=i\pi T(\Delta_0+B).
\end{align}
Because $D_{L,R}^{\rm low}=(D_{L,R}^{\rm up})^*$, the two
imaginary suppressions are $\beta_-=\pi T|\Delta_0-B|/2$ and
$\beta_+=\pi T(\Delta_0+B)/2$. The relative pole bypass contributes
\begin{equation}
\op{Re}(D_L-D_R)
=i\pi T\op{Res}_{\tau=p}E_1
=-\pi Tq=-2\phi
\end{equation}
on the indicated sheet. Thus
$D_L=\delta-\phi+i\beta_-$ and
$D_R=\delta+\phi+i\beta_+$, with a common real phase $\delta$. The relative phase agrees continuously with the AE limit $\Delta_0\to0$.

The local coupling is
\begin{equation}
g_{\rm DK1}(\tau)=
-\frac{\Omega_0\sech\tau[\Delta_0\tanh\tau+B]}{2E_1^2(\tau)}.
\end{equation}
The relation $\Delta_k=\sigma_k i\Omega_k$ at the roots
fixes the sign via Eq.~\eqref{eq:gamma-result}:
\begin{equation}
\Gamma_R=-1,\qquad
\Gamma_L=
\begin{cases}-1,&B>\Delta_0,\\+1,&\Delta_0>B.\end{cases}
\end{equation}
In the contour sectors connected to the AE and RZ geometries by deformations preserving their intersections, the unit orientations $n_L=n_R=1$ are inherited from Appendix~\ref{app:rz}. The local factors give $\sigma=+1$ for $B>\Delta_0$ and $-1$ for $\Delta_0>B$, producing Eq.~\eqref{eq:full_DK1_pair_probability}. These same relative signs follow from the exact DK1 probability when expressed in terms of the two contour suppressions and their relative phase.

Translation by $i\pi$ on the respective left and right
lifted contours gives $2i\beta_-$ and $2i\beta_+$, using
Eq.~\eqref{eq:common-strip-period}. Under this translation
$\Delta$ is unchanged but $\Omega$ reverses sign, hence
$g(\tau+i\pi)=-g(\tau)$ and the local factors alternate.
The two geometric sums are those of Eq.~\eqref{eq:full_DK1_independent_sum}.

\subsection{Exact normalization, double series, and unitary representation}

To verify the probability-level factorization by comparison
with the known exact solution, divide the primitive
numerator and normalization in
Eq.~\eqref{eq:full_DK1_exact_normalization} by
$2e^{-(\beta_-+\beta_+)}$.

This gives
\begin{equation}
P_{\rm rec}^{\rm DK1}
=\frac{\cosh(\beta_+-\beta_-)+\sigma\cos(2\phi)}
{\cosh(\beta_-+\beta_+)+\cosh(\beta_+-\beta_-)}.
\end{equation}
For $B>\Delta_0$, $(\beta_-+\beta_+,\beta_+-\beta_-)=(\pi TB,\pi T\Delta_0)$;
for $\Delta_0>B$ the two values are interchanged.
With the respective signs of $\sigma$, both branches agree
with Eq.~\eqref{eq:full_DK1_exact_Pna}.

To see the independent-sum deficit explicitly, write
$x=e^{-2\beta_-}$ and $y=e^{-2\beta_+}$.
The cross term of $|\mathcal A_{\rm sum}^{\rm DK1}|^2$
is identical to the cross term of the factorized
probability. Subtracting the diagonal contributions gives
\begin{align}
\frac{x+y}{(1+x)(1+y)}
-\frac{x}{(1+x)^2}-\frac{y}{(1+y)^2}
=\frac{(x-y)^2}{(1+x)^2(1+y)^2}.
\end{align}
This proves Eq.~\eqref{eq:full_DK1_sum_deficit}. The
two separately convergent expansions of $(1+x)^{-1}$
and $(1+y)^{-1}$ then give Eq.~\eqref{eq:full_DK1_double_sum}.

An equivalent representation of this probability uses a product of three unitary matrices for $\Omega_0>B$:
\bse
\begin{align}
R_{\beta_-}&=\frac{1}{\sqrt{1+e^{-2\beta_-}}}
\begin{bmatrix}1&-e^{-\beta_-}\\ e^{-\beta_-}&1\end{bmatrix},
\label{eq:full_DK1_Ralpha}\\
R_{\beta_+}&=\frac{1}{\sqrt{1+e^{-2\beta_+}}}
\begin{bmatrix}1&-\sigma e^{-\beta_+}\\ \sigma e^{-\beta_+}&1\end{bmatrix},\\
U_\phi&=\op{diag}(e^{i\phi},e^{-i\phi}).
\label{eq:full_DK1_UPhi}
\end{align}
\ese
For an initial first-channel vector, the factorized amplitude uses the $(2,1)$ element of $R_{\beta_+} U_\phi R_{\beta_-}$, with the rightmost matrix acting first. Matrix multiplication gives
\begin{equation}
\mathcal A_{\rm rec}^{\rm DK1}=e^{i\delta}(R_{\beta_+} U_\phi R_{\beta_-})_{21}
= e^{i\delta} \frac{e^{-\beta_--i\phi}+\sigma e^{-\beta_++i\phi}}
{\sqrt{(1+e^{-2\beta_-})(1+e^{-2\beta_+})}}.
\label{eq:full_DK1_rec_amplitude}
\end{equation}
The modulus squared is
\begin{equation}
P_{\rm rec}^{\rm DK1}
=
\frac{e^{-2\beta_-}+e^{-2\beta_+}
+2\sigma e^{-(\beta_-+\beta_+)}\cos(2\phi)}
{(1+e^{-2\beta_-})(1+e^{-2\beta_+})}.
\label{eq:full_DK1_rec_probability}
\end{equation}
For both $B>\Delta_0$ and $\Delta_0>B$, Eq.~\eqref{eq:full_DK1_rec_probability} coincides with the normalized two-point result in Eq.~\eqref{eq:full_DK1_exact_normalization}.

The two normalized rotations incorporate the unequal endpoint
scales, while $U_\phi$ accounts for the relative contour phase.
The matrix product provides a unitary representative of the exact transition probability, with scattering phases unspecified.

The exact gamma-function coefficient in the crossing regime $\Delta_0<B$ and above threshold $\Omega_0>B$ is~\cite{Zlatanov2017}
\bse
\begin{align}
C_{\rm DK1}
&=
\frac{
\Gamma[\frac12+\frac{iT}{2}(\Delta_0+B)]
\Gamma[\frac12+\frac{iT}{2}(\Delta_0-B)]
}{
\Gamma[\frac12-\frac{Tq}{2}+\frac{iT\Delta_0}{2}]
\Gamma[\frac12+\frac{Tq}{2}+\frac{iT\Delta_0}{2}]
},
\\
q&=\sqrt{\Omega_0^2-B^2}.
\end{align}
\ese
Its modulus squared is
\begin{equation}
|C_{\rm DK1}|^2
=
\frac{\cosh(\pi T\Delta_0)+\cos(\pi Tq)}
{\cosh(\pi T\Delta_0)+\cosh(\pi TB)}.
\end{equation}
The endpoint gaps fix the hyperbolic scales, and the relative pole period fixes the trigonometric phase.

\subsection{Contour actions below threshold}

For $\Omega_0<B$, set $q_0=\sqrt{B^2-\Omega_0^2}$. The pole expansion
has the leading term $q_0^2/(\tau-p)^2$ in
$E_1^2$. The residues of the quasienergy on its two
sheets are therefore $\pm q_0$; the corresponding pole
periods are purely imaginary.

To determine the action differences between the two
turning points, it is convenient to use the auxiliary
coordinate $u=\tanh\tau$. The phase differential is
\begin{equation}
TE_1(\tau)\,d\tau
=\frac{Tq_0\sqrt{(u-u_1)(u-u_2)}}{1-u^2}\,du,
\label{eq:full_DK1_subthreshold_diff}
\end{equation}
where $u_1,u_2$ are the roots of the quadratic in the main
text. Place a cut joining the two roots outside the physical
interval $-1<u<1$. For $\Delta_0>q_0$, the cut is the real segment
with both endpoints below $-1$; for $\Delta_0<q_0$, it connects the
conjugate roots through the real axis at $u<-1$, as obtained
by mapping a vertical segment between the roots in the
$\tau$ plane. On the sheet with positive gap for real time,
the residues at $u=\pm1$ and at infinity are
\begin{align}
\op{Res}_{u=-1}(TE_1\,d\tau)&=\frac{T E_-}{2},&
\op{Res}_{u=1}(TE_1\,d\tau)&=-\frac{T E_+}{2},
\notag\\
\op{Res}_{u=\infty}(TE_1\,d\tau)&=Tq_0.
\end{align}
Here the residues refer to the differential expressed in
$u$. A counterclockwise circuit around the cut gives
$-2\pi i$ times the sum of these three residues.
The integral between the roots on one side of the cut is
half this oriented cycle, since the square root changes
sign on the two sides.

First consider $\Delta_0>q_0$, so that both turning points are on
the horizontal line $\op{Im}\tau=\pi/2$ to the left of the
pole. The contour to the leftmost transition point retains
the suppression $\beta_-$ fixed by the left endpoint.
The phase difference to the rightmost point along the
physical continuation below the cut in the $\tau$ plane
is
\begin{equation}
D_R-D_L=i\frac{\pi T}{2}(E_+-E_--2q_0)
=i(\beta_+-\beta_--2\xi_0),
\label{eq:full_DK1_subthreshold_diff_LR}
\end{equation}
where $\xi_0=\pi Tq_0/2$. The two actions share a real part,
and this difference combined with $\op{Im}D_L=\beta_-$
gives Eq.~\eqref{eq:full_DK1_subthreshold_actions}.
It is positive imaginary since
$(E_+-E_-)/2=\min(B,\Delta_0)>q_0$ in this regime.

Next consider $\Delta_0<q_0$, which necessarily implies $\Delta_0<B$.
The transition points are related by
$\tau_2=\tau_1^*+i\pi$.
The left continuation to the second point and the direct
continuation to the first point have actions related by
$D_2^{(L)}=D_1^*+2i\beta_-$.
In this configuration the path along the left side in the
$\tau$ plane corresponds to the oppositely oriented half
cycle in the $u$ plane. The residues therefore give
\begin{equation}
D_2^{(L)}-D_1=i\pi T(q_0-\Delta_0).
\end{equation}
Combining the two relations yields
$\op{Im}D_1=\pi T(B-q_0)/2$ and
$\op{Im}D_2^{(L)}=2\beta_--\op{Im}D_1$,
as quoted in Eq.~\eqref{eq:full_DK1_split_actions}.
The analogous continuation through the right asymptotic
region gives $D_2^{(R)}=D_1^*+2i\beta_+$. 

The exact scalar factorization follows independently by
setting $\cos(2\phi)=\cosh(2\xi_0)$ in the probability identity
derived above. Its numerator factors as in
Eq.~\eqref{eq:full_DK1_subthreshold_prob}, including both
values of $\sigma$. In this regime $U_\phi$ in
Eq.~\eqref{eq:full_DK1_UPhi} ceases to be unitary for
imaginary $\phi$; the exact continuation is the scalar
probability identity.

\subsection{Critical boundaries and limiting models}

At $\Omega_0=B$ the double-pole coefficient in
$E_1^2$ vanishes and, for $\Delta_0B>0$,
$E_1\sim\sqrt{2\Delta_0B}\,(\tau-p)^{-1/2}$.
At $\Omega_0^2+\Delta_0^2=B^2$ the two zeros coalesce, and the cut
period between them vanishes. The individual
simple-transition-point local connection formula is not
valid at this double zero. At $\Delta_0=B$ the initial gap
vanishes; the BB endpoint treatment in
Appendix~\ref{app:bb} then supplies the appropriate
projection.

The RZ and AE limits illustrate directly the equal-period
normalization. In the RZ limit $B\to0$,
$\beta_-=\beta_+=\pi T\Delta_0/2$, $\sigma=-1$, and $\phi=\pi T\Omega_0/2$.
In the AE limit $\Delta_0\to0$, $\beta_-=\beta_+=\pi TB/2$ and
$\sigma=+1$. The common-period probabilities reduce,
respectively, to
\begin{align}
P_{\rm na}^{\rm RZ}
&=\frac{\sin^2(\pi T\Omega_0/2)}{\cosh^2(\pi T\Delta_0/2)},\\
P_{\rm na}^{\rm AE}
&=\frac{\cos^2(\phi)}{\cosh^2(\pi TB/2)}.
\end{align}
The AE expression extends analytically below $\Omega_0=B$ by
$\phi=i\xi_0$; at $\Omega_0=B$ it has a continuous limit.
In both equal-period cases the discrepancy
\eqref{eq:full_DK1_sum_deficit} vanishes. At the BB limit
$\Delta_0=B$, $\beta_-=0$ and the ordinary left-ladder geometric
series no longer converges. The physical diabatic
probability obtained using the BB endpoint projection is
the continuous $\Delta_0\to B$ limit of the known diabatic result,
\begin{equation}
P_d^{\rm BB}
=\frac{1}{2}\left[1-\frac{\cos(2\phi)}{\cosh(\pi TB)}\right],
\end{equation}
where $2\phi$ is the BB phase scale defined in
Eq.~\eqref{eq:bb-actions-main}, with the same scalar continuation when $\Omega_0<B$.

\section{Reduced and full DK2: imaginary pole cycles and endpoint periods}

\subsection{Reduced model}
\label{app:dk2reduced}

For $\Delta_0=0$, the gap is
$E_2(\tau)=\sqrt{\Omega_0^2+B^2\tanh^2\tau}$.
Write $E_{\infty}=\sqrt{B^2+\Omega_0^2}$ and $\vartheta=\arctan(\Omega_0/B)$.
The two representatives are $\tau_{+,0}=i\vartheta$,
$\tau_{-,0}=i(\pi-\vartheta)$, with the pole
$p_0=i\pi/2$ between them.
The coupling
\begin{equation}
g_{\rm red}(\tau)=
-\frac{B\Omega_0\sech^2\tau}{2E_2^2(\tau)}
\end{equation}
is $i\pi$ periodic. Since $\Delta(\tau_{+,0})=+i\Omega_0$
and $\Delta(\tau_{-,0})=-i\Omega_0$, the local factors in
Eq.~\eqref{eq:gamma-result} are $\Gamma_+=-1$
and $\Gamma_-=+1$ in every strip.

The action of the dominant point follows from the straight
physical-sheet contour $\tau=iy$:
\begin{align}
D_{+,0}&=iT\int_0^\vartheta
\sqrt{\Omega_0^2-B^2\tan^2y}\,dy
=\frac{i\pi T}{2}(E_{\infty}-B).
\label{eq:dk2-primitive-integral}
\end{align}
For example, the substitution $\tan y=(\Omega_0/B)\sin\theta$
reduces the real integral to
\begin{equation*}
\frac{\Omega_0^2}{B}\int_0^{\pi/2}
\frac{\cos^2\theta}{1+(\Omega_0/B)^2\sin^2\theta}\,d\theta,
\end{equation*}
which evaluates to $\pi(E_{\infty}-B)/2$.

The upper-point contour can be evaluated without passing through the
lower transition point. In the open right half-plane,
$E_2$ is analytic and nonzero on the continuation of the
physical sheet. It is $i\pi$ periodic there, with positive
limit $E_{\infty}$ as $\op{Re}\tau\to+\infty$. Consequently, for any real
$x>0$,
\begin{equation}
T\int_x^{x+i\pi}E_2(\tau)\,d\tau=i\pi TE_{\infty}.
\end{equation}
Indeed, the integral is independent of $x$ by periodicity and equals
$i\pi TE_{\infty}$ in the limit $x\to+\infty$. The right-hand semicircle in
Fig.~\ref{fig:reduced_DK2} is deformable on this sheet to the contour
$0\to x\to x+i\pi\to i\pi\to\tau_{-,0}$. The horizontal contributions
cancel, and the final segment from $i\pi$ down to $\tau_{-,0}$
contributes $-D_{+,0}$ by reflection and periodicity. Hence
\begin{equation}
D_{-,0}=i\pi TE_{\infty}-D_{+,0}=\frac{i\pi T}{2}(E_{\infty}+B).
\end{equation}
The action difference is therefore $i\pi TB$, in agreement with the
right-hand half-cycle of the intervening pole, where
$E_2(\tau)=B/(\tau-p_0)+O(\tau-p_0)$.
Periodic continuation through the right half-plane adds $i\pi TE_{\infty}$
per strip to both families, giving
\bse
\begin{align}
D_{+,n}&=i\left[\frac{\pi T}{2}(E_{\infty}-B)+n\pi TE_{\infty}\right],\\
D_{-,n}&=i\left[\frac{\pi T}{2}(E_{\infty}+B)+n\pi TE_{\infty}\right].
\end{align}
\ese
The primitive signed pair is $-2e^{-\beta}\sinh \xi$,
where $\xi=\pi TB/2$, $\beta=\pi TE_{\infty}/2$.
The local factors do not alternate, so the series ratio
is $+e^{-2\beta}$. Equation~\eqref{eq:common-ladder-sum}
gives Eq.~\eqref{eq:reduced_DK2_ladder_amplitude} with the real reference point $\tau=0$.

For small $\Omega_0$, $E_{\infty}-B=\Omega_0^2/(E_{\infty}+B)$ exhibits the closing action scale at the real crossing. The exact resummation gives the limit $P_{\rm na}^{\rm red}\to1$. In the constant-Hamiltonian limit $B\to0$ the apparent pole is removable and the probability vanishes.

\subsection{Nonzero offset}
\label{app:dk2full}

For the full DK2 model, the roots and gaps are those of
Sec.~\ref{sec:full_DK2}. At $p_n=i\pi(n+1/2)$, one has
$\tanh(p_n+\epsilon)=1/\epsilon+O(\epsilon)$; on the
sheet with positive residue,
\begin{equation}
E_2(p_n+\epsilon)=\frac{B}{\epsilon}+\Delta_0+O(\epsilon).
\end{equation}
The action of the lowest upper-half-plane root can be evaluated
explicitly by using the detuning $u=\Delta_0+B\tanh\tau$ as the contour
coordinate. With $\Delta_\pm=\Delta_0\pm B$,
\begin{equation}
D_c=\frac{T}{2}\int_{u_0}^{i\Omega_0}
\sqrt{\Omega_0^2+u^2}\left(\frac{1}{u-\Delta_-}-\frac{1}{u-\Delta_+}\right)du .
\end{equation}
The physical reference $u_0$ lies between $\Delta_-$ and $\Delta_+$. Its
choice changes only the real part of the action. It suffices to
consider $\Delta_0\ge0$, since changing the sign of $\Delta_0$ interchanges the
asymptotic ends.

In the crossing regime $\Delta_0<B$ we may choose $u_0=0$ and use the
vertical segment $u=iy$, $0\le y\le \Omega_0$. For real $b\ne0$ the elementary
integral
\begin{equation}
\int_0^{\Omega_0}\frac{\sqrt{\Omega_0^2-y^2}}{b^2+y^2}\,dy
=\frac{\pi}{2}\left(\frac{\sqrt{\Omega_0^2+b^2}}{|b|}-1\right)
\end{equation}
gives
\begin{equation}
\op{Im}D_c=\frac{\pi T}{4}(E_-+E_+-2B).
\end{equation}
In the no-crossing regime $\Delta_0>B$, the continuation from $u_0$ to
zero passes above $\Delta_-$, giving the half-residue contribution
$i\pi TE_-/2$. The vertical segment from zero to $i\Omega_0$ now contributes
$\pi T(E_+-E_--2B)/4$ to the imaginary part. The sum is identical to
the crossing result, and $\Delta_0=B$ follows by continuity for $\Omega_0>0$.
Consequently,
\begin{align}
2i\op{Im}D_c
&=i\pi T\left(\frac{E_-+E_+}{2}-B\right).
\label{eq:full-dk2-common-action}
\end{align}

The two upper-point contours in Fig.~\ref{fig:full_DK2} can each
be deformed to a vertical strip cycle at their respective asymptotic
ends, followed by the reflected lower-point contour. The gap is
$i\pi$ periodic on either continuation at sufficiently large
positive or negative real part, as follows from its respective
positive asymptotic value. The vertical strip integrals are therefore
$\Pi_+=i\pi TE_+$ and $\Pi_-=i\pi TE_-$. The horizontal segments
cancel by periodicity, and the final segment from the upper boundary
to $\tau_{-,0}$ gives $D_c^*$ by reflection and the relation
$\tau_{-,0}=i\pi+\tau_{+,0}^*$. Hence
\bse
\begin{align}
D_{-,0}^{\mathrm{R}}-D_c&=\Pi_+-2i\op{Im}D_c=2i\xi_+,\\
D_{-,0}^{\mathrm{L}}-D_c&=\Pi_--2i\op{Im}D_c=2i\xi_-.
\end{align}
\ese
Both differences are purely imaginary, and their sum is
$2i(\xi_++\xi_-)=2i\pi TB$, consistent with the pole residue.
The two periods and two action differences thus
determine the four scales $\beta_+,\beta_-,\xi_+,\xi_-$ directly from the
quasienergy differential. In particular,
$\beta_+-\xi_+=\beta_--\xi_-=\op{Im}D_c=\varkappa$.

For each of the two lifts the lower root has $\Delta=i\Omega_0$
and the upper root $\Delta=-i\Omega_0$, so the local connection
factors in Eq.~\eqref{eq:gamma-result} are $-1$ and $+1$,
respectively. Both $\Delta$ and $\Omega$ are $i\pi$
periodic. Accordingly, the local factors repeat rather
than alternate. The two ladders have actions
\bse
\begin{align}
D_{+,n}^{\rm R}&=D_c+2in\beta_+,\\
D_{-,n}^{\rm R}&=D_c+2i\xi_++2in\beta_+,\\
D_{+,n}^{\rm L}&=D_c+2in\beta_-,\\
D_{-,n}^{\rm L}&=D_c+2i\xi_-+2in\beta_-.
\end{align}
\ese
Their respective geometric ratios are $e^{-2\beta_+}$ and
$e^{-2\beta_-}$. This yields
Eqs.~\eqref{eq:full_DK2_right_ladder}
and~\eqref{eq:full_DK2_left_ladder}.

The known gamma-function coefficient in
Eq.~\eqref{eq:full_DK2_exact_coefficient} displays the exact
connection scales. Using
\begin{equation}
|\Gamma(1+ix)|^2=\frac{\pi x}{\sinh(\pi x)}
\end{equation}
gives Eq.~\eqref{eq:full_DK2_exact_probability}.
Expanding each hyperbolic sine as
$\sinh x=e^x(1-e^{-2x})/2$ gives the factorization
in Eq.~\eqref{eq:full-dk2-compact-factorization}, because
\begin{equation}
e^{-(\beta_++\beta_--\xi_+-\xi_-)}
=\exp[-2\op{Im}D_c].
\end{equation}
The two independent denominator ratios are set by the
endpoint gaps, and the two finite numerator factors are
determined by the differences of contour actions.
Comparing with the separately summed contour factors proves
the geometric-mean identity in
Eq.~\eqref{eq:full_DK2_geometric_mean} and the double
geometric expansion in Eq.~\eqref{eq:full_DK2_double_sum}.
The ordering and bounds in Eqs.~\eqref{eq:full_DK2_bracket}
and~\eqref{eq:full_DK2_error_bound} follow from the common positive
shift $\varkappa$ in the two denominators. In particular,
\begin{equation}
h_\varkappa'(x)=\frac{2e^{-2x}(1-e^{-2\varkappa})}{[1-e^{-2(x+\varkappa)}]^2}>0
\end{equation}
for $\varkappa>0$, which gives the ordering of the right and left ladder
probabilities according to the sign of $\Delta_0$.

For $\Delta_0\to0$, $E_+=E_-=E_{\infty}$ and $\xi_+=\xi_-=\pi TB/2$,
so the exact connection formula reduces to the reduced-model
result. In the weak-coupling crossing regime $|\Delta_0|<B$,
\begin{equation}
E_++E_--2B=\frac{B\Omega_0^2}{B^2-\Delta_0^2}+O(\Omega_0^4).
\end{equation}
The real crossing is $\tanh\tau_0=-\Delta_0/B$ and the physical
detuning slope is $(B^2-\Delta_0^2)/(BT)$, recovering the LMSZ
exponent as $\Omega_0\to0$ at fixed $|\Delta_0|<B$.

The weak-coupling limits of the exact probability follow directly
from the four contour scales. For $|\Delta_0|<B$ and $\Omega_0\to0^+$,
$\xi_+\to \beta_+$ and $\xi_-\to \beta_-$, yielding unity. For $\Delta_0>B$,
expansion of the endpoint gaps instead gives
\begin{equation}
\xi_-=\frac{\pi TB\,\Omega_0^2}{4(\Delta_0^2-B^2)}+O(\Omega_0^4),
\qquad \Omega_0\to0^+,
\label{eq:full_DK2_V_weak}
\end{equation}
while $\xi_+\to\pi TB$ and $\varkappa\to \pi T(\Delta_0-B)/2$.
The factor $1-e^{-2\xi_-}$ therefore vanishes quadratically with $\Omega_0$,
and the exact transition probability tends to zero.
The upper member of the left contour pair has an action
arbitrarily close to that of the lower member in this limit:
their opposite local signs give a cancellation that is missed by
the one-point DDP expression, even if $\varkappa$ is large. For $\Delta_0<-B$,
the same reasoning applies with $\xi_+$ and $\xi_-$ interchanged.

In the joint limit $\Omega_0\to0^+$ and $T\to\infty$ with $B$, $\Delta_0>B$,
and $T\Omega_0^2$ fixed, the action scales satisfy
\begin{align}
\varkappa&=\frac{\pi T}{2}(\Delta_0-B)+O(T\Omega_0^2),\\
\xi_+&=\pi TB+O(T\Omega_0^2),\\
\xi_-&=\frac{\pi TB\Omega_0^2}{4(\Delta_0^2-B^2)}+O(T\Omega_0^4).
\end{align}
Since $\beta_\pm=\varkappa+\xi_\pm$, both denominator
corrections and the numerator correction $e^{-2\xi_+}$
in Eq.~\eqref{eq:full-dk2-compact-factorization} vanish
in this limit. Only the finite factor $1-e^{-2\xi_-}$
survives, yielding Eq.~\eqref{eq:full_DK2_nonuniform}.

At the boundary $\Delta_0=B>0$ one has $E_-=\Omega_0$ for $\Omega_0>0$ and
$E_+=\sqrt{\Omega_0^2+4B^2}$. Consequently,
\begin{align}
\beta_-&=\frac{\pi T\Omega_0}{2},\\
\xi_-&=\frac{\pi T}{4}\Omega_0+O(\Omega_0^2),
\end{align}
whereas $\xi_+$ and $\beta_+$ both approach $\pi TB$. The exact probability
then tends to $1/2$, because $\sinh \xi_-/\sinh \beta_-\to1/2$.
The limit at $\Delta_0=-B$ follows by interchanging the endpoints.
This completes the three weak-coupling limits in
Eq.~\eqref{eq:full_DK2_weak_limit}. They are taken with $T,B$
fixed, so the boundary value refers to approach from a nonzero
coupling rather than scattering at a degenerate asymptotic endpoint.

In the constant-Hamiltonian limit $B\to0$ at fixed $\Omega_0>0$,
the exact probability vanishes. The zero-parameter values of the
gamma-function coefficient are understood by continuity.

\section{Common four-family theory of Carroll-Hioe and Kato-Nakamura-Lakshmanan}
\label{app:hc}
\label{app:knl}

\subsection{A common quasienergy differential}

For both models, the change of variable $y=\sinh\tau$ reduces
the phase differential to
\begin{equation}
\omega=TE(\tau)d\tau
=\frac{T\sqrt{q(y)}}{1+y^2}\,dy,
\label{eq:four-common-differential}
\end{equation}
where $q(y)$ is a real quadratic with a pair of conjugate
roots $y_\pm$:
\bse
\begin{align}
q(y)&=\Omega_0^2+(S+By)^2,
&\quad\text{(CH)},\\
q(y)&=(S+By)^2+\Omega_0^2(1+y^2),
&\quad\text{(KNL)}.
\end{align}
\ese
Write $q(y)=E_{\infty}^2(y-y_+)(y-y_-)$, with $E_{\infty} >0$
and $\op{Im}y_+>0$. The roots are
\bse
\begin{align}
y_\pm^{\modelHC}&=\frac{-S\pm i\Omega_0}{B},&
E_{\infty}^{\modelHC}&=B,\\
y_\pm^{\rm KNL}&=
\frac{-SB\pm i\Omega_0\sqrt{S^2+\Omega_0^2+B^2}}{\Omega_0^2+B^2},&
E_{\infty}^{\rm KNL}&=\sqrt{\Omega_0^2+B^2},
\end{align}
\ese
The two-sheeted quasienergy surface of the differential
\eqref{eq:four-common-differential} has genus zero.
Its finite poles are $y=\pm i$, and the inverse map
$\tau=\arsinh y$ has two branches over each point
modulo $2\pi i$. Together, these properties generate the
four families in Secs.~\ref{sec:hc} and~\ref{sec:knl}.

We first take $S>0$ in CH and $\Omega_0,B,S>0$ in KNL,
so the vertical cut joining the roots lies to the left of the
poles. Set $y_c=\op{Re}y_+$, choose the exterior sheet
$\sqrt{q(y)}\sim E_{\infty} y$ at infinity, and take the real
reference point $\tau_c=\arsinh y_c$ on the right bank.
The physical gap there is positive. Let
$\lambda=\sqrt{q(i)}$ on this sheet. Then
$\sqrt{q(-i)}=\lambda^*$, and the only residue data needed are
\bse
\begin{align}
\op{Res}_{y=i}\omega&=\frac{T\lambda}{2i},\\
\op{Res}_{y=-i}\omega&=-\frac{T\lambda^*}{2i},\\
\op{Res}_{y=\infty}\omega&=-TE_{\infty}.
\end{align}
\label{eq:four-common-residues}
\ese
The parameters of the two models give
\bse
\begin{align}
\lambda_{\modelHC}&=\sqrt{\Omega_0^2+(S+iB)^2}=\lambda_T/T,\\
\lambda_{\rm KNL}&=S+iB .
\end{align}
\ese
The CH square root uses the branch specified in the main
text.
The map $y=\sinh\tau$ is locally quadratic at
$p_k=i\pi(k+1/2)$:
\begin{equation}
y-i(-1)^k=\frac{i(-1)^k}{2}(\tau-p_k)^2
+O((\tau-p_k)^4).
\end{equation}
Hence the time-plane residues of $E$ on these lifts
are twice those of $\omega/T$ in the $y$ plane:
\begin{equation}
r_{p_{2n}}=-i\lambda,\qquad
r_{p_{2n+1}}=i\lambda^*.
\end{equation}
The general spiral law \eqref{eq:common-pole-spiral} thus
gives Eq.~\eqref{eq:HC_spirals} for CH. For KNL the corresponding
residues are $B-iS$ and $B+iS$, so the successive poles
also have spirals with opposite senses of winding.
A full circuit around either $y$ pole lifts to a half-turn
around the corresponding time-plane pole, thereby exchanging
the two inverse branches without reversing the differential
sheet.

\subsection{The four contour actions}

Let $D_{1,0}=\int_{y_c}^{y_+}\omega$ on the right bank
of the cut, and let the corresponding lower path have action
$D_{1,0}^*$. A counterclockwise contour surrounding the cut
has integral $2(D_{1,0}-D_{1,0}^*)$, since the sign of the
square root is reversed on the other bank. Deforming it to
infinity and subtracting the finite pole residues gives
\bse
\begin{align}
4i\op{Im}D_{1,0}
&=2\pi iT(E_{\infty}-\op{Im}\lambda),\\
\op{Im}D_{1,0}
&=\frac{\pi T}{2}(E_{\infty}-\op{Im}\lambda).
\end{align}
\ese
Insert a counterclockwise circuit about $y=i$ before
approaching $y_+$. It exchanges the two inverse-sinh
branches while preserving the differential sheet, giving
the second root $i\pi-\zeta$ in the time plane. Thus
\begin{equation}
D_{2,0}-D_{1,0}=2\pi i\op{Res}_{y=i}\omega
=\pi T\lambda.
\label{eq:four-common-first-cycle}
\end{equation}

To reach the upper half-cell, take a path $\mathcal L$ from
the right bank of $y_c$ to the left bank through a large
upper semicircle. The boundary of the upper half-plane cut
along $[y_c,y_+]$ encloses $y=i$. The two cut banks contribute
$-2D_{1,0}$ with the positive boundary orientation, and
the residue theorem gives
\begin{equation}
\int_{\mathcal L}\omega-2D_{1,0}
=2\pi i\op{Res}_{y=i}\omega .
\end{equation}
The continuation on the left bank to $y_-$ contributes
$-D_{1,0}^*$ and lifts to $i\pi-\zeta^*$. Its action is
\begin{equation}
D_{3,0}=2D_{1,0}-D_{1,0}^*+\pi T\lambda.
\end{equation}
The next counterclockwise circuit about $y=-i$ interchanges
the inverse branches again, reaching $2\pi i+\zeta^*$
and contributing
\begin{equation}
D_{4,0}-D_{3,0}
=2\pi i\op{Res}_{y=-i}\omega=-\pi T\lambda^*.
\end{equation}

At either real asymptotic end the physical gap tends to
$E_{\infty}$. Closing the $2\pi i$-translated phase
paths through the right end, as in
Eq.~\eqref{eq:common-strip-period}, gives
$D_{j,n+1}-D_{j,n}=2\pi iTE_{\infty}$.
Define the generic scales
\begin{equation}
\beta=\frac{\pi TE_{\infty}}{2},\qquad
\phi+i\xi=\frac{\pi T\lambda}{2}.
\end{equation}
With a common real reference phase $\delta$ defined by $\op{Re}D_{1,0}=\delta-\phi$, all four actions are
\bse
\begin{align}
D_{1,n}&=\delta-\phi+i[(4n+1)\beta-\xi],\\
D_{2,n}&=\delta+\phi+i[(4n+1)\beta+\xi],\\
D_{3,n}&=\delta+\phi+i[(4n+3)\beta-\xi],\\
D_{4,n}&=\delta-\phi+i[(4n+3)\beta+\xi].
\end{align}
\label{eq:four-common-actions}
\ese
The parameter assignments are $(\beta,\phi,\xi)=(\pi TB/2,\pi\mu/2,\pi\nu/2)$ for CH and $(\beta,\phi,\xi)=(\pi TE_{\infty}/2,\pi TS/2,\pi TB/2)$ for KNL. These actions agree with Eqs.~\eqref{eq:CH_primitive_actions} and~\eqref{eq:knl-actions}, using the same common-phase convention.
The two successive pole periods have opposite real parts
and equal imaginary parts; their magnitude and the cell
period are determined before any local-factor summation.

For CH with $S<0$, the transformation
$\tau\mapsto-\tau^*$ reflects the lifted contours and
takes $D\mapsto-D^*$, up to a common real reference
phase, whereas the continued $\lambda$ changes to
$-\lambda^*$ when $S$ changes sign. Equivalently, $\phi$
changes sign while $\xi$ and $\beta$ are unchanged. The resulting
scalar probability is even in $S$. For $S=0$ the two distinct
pole continuations may meet on the projected cut, so that
the formulas are understood by continuity.

\subsection{Local factors and complementary normalizations}

The derivative couplings of the two models are
\bse
\begin{align}
g_{\modelHC}(\tau)&=-\frac{\Omega_0B\sech\tau}
{2E_{\modelHC}^2(\tau)},\\
g_{\rm KNL}(\tau)&=-\frac{\Omega_0\Delta'(\tau)}{2E_{\rm KNL}^2(\tau)}.
\end{align}
\ese
For CH, the zeros $y_+$ and $y_-$ solve
$S+B y=+i\Omega_0$ and $-i\Omega_0$, respectively.
The two inverse branches over each $y$ root have the same
ratio $\Delta/\Omega$; hence
\begin{equation}
(\Gamma_1,\Gamma_2,\Gamma_3,\Gamma_4)_{\modelHC}
=(-1,-1,+1,+1).
\end{equation}
For KNL, $\Delta(i\pi-\tau)=-\Delta(\tau)$ and
$\Delta(\tau+2\pi i)=\Delta(\tau)$. At the
first root $\Delta(\zeta)=-i\Omega_0$, and the other roots
follow by inverse-branch exchange and conjugation.
Therefore the factors are
\begin{equation}
(\Gamma_1,\Gamma_2,\Gamma_3,\Gamma_4)_{\rm KNL}
=(+1,-1,+1,-1).
\end{equation}
Both sign patterns repeat under $2\pi i$ translation.

Remove the common phase $e^{i\delta}$ and put $r=e^{-2\beta}$.
Using one overall minus sign for CH to agree with the
representative in Sec.~\ref{sec:hc}, the first pair is
\bse
\begin{align}
\ell_{\modelHC}
&=2e^{-\beta}(\cos \phi\cosh \xi-i\sin \phi\sinh \xi),\\
\ell_{\rm KNL}
&=2e^{-\beta}(\cos \phi\sinh \xi-i\sin \phi\cosh \xi).
\end{align}
\ese
In the first cell, the upper pair is $-r \ell_{\modelHC}^*$
for CH and $+r \ell_{\rm KNL}^*$ for KNL,
and successive cells have ratio $r^2$.
Equation~\eqref{eq:common-four-family-sum} therefore gives
\bse
\begin{align}
e^{-i\delta}\mathcal A_{\rm ladd}^{\modelHC}
&=\frac{\cos \phi\cosh \xi}{\cosh \beta}
-i\frac{\sin \phi\sinh \xi}{\sinh \beta},\\
e^{-i\delta}\mathcal A_{\rm ladd}^{\rm KNL}
&=\frac{\cos \phi\sinh \xi}{\sinh \beta}
-i\frac{\sin \phi\cosh \xi}{\cosh \beta}.
\end{align}
\ese
After the respective parameter substitutions, these are
exactly the amplitude representatives used for
Eqs.~\eqref{eq:HC_ladder_probability} and~\eqref{eq:knl-exact}.
The two different sign patterns interchange the hyperbolic denominators.

In CH, the collision condition is
$\Omega_0^2+(S\pm iB)^2=0$, which for real parameters
with $\Omega_0,B>0$ requires $S=0$ and $\Omega_0=B$. The limiting exact
probability is that of AE, including its subthreshold
continuation. In KNL, the limit $B=0$ gives rotated RZ,
and $S=0$ gives reduced DK2. In both of these KNL limits,
the action relations are taken by continuity from the
generic cut. When $\Omega_0\to0$ at fixed $B>0$, the first turning point reaches the real crossing and $\beta-\xi$ vanishes; the exact probability approaches unity. If $S=B=0$ and $\Omega_0>0$, the Hamiltonian is
constant, the apparent finite time-plane poles and zeros
cancel, and the transition probability vanishes.

%

\end{document}